\documentclass[11pt]{scrartcl}

\providecommand{\IfDocumentMetadataT}[1]{\IfDocumentMetadataTF{#1}{}}
\providecommand{\IfDocumentMetadataF}[1]{\IfDocumentMetadataTF{}{#1}}
\usepackage{xy-format}
\usepackage{xy-theorem}
\usepackage{xy-math}
\usepackage{fancyhdr}
\usepackage{longtable}
\DeclareFieldFormat{eprint:arxiv}{\href{https://arxiv.org/abs/#1}{arXiv:\space#1}}

\theoremstyle{xyplain}
\newtheorem{corollary}[theorem]{Corollary}
\newcommand{\Cov}{\operatorname{Cov}}
\newcommand{\W}{\mathcal W}
\definecolor{resultink}{RGB}{25,62,83}
\definecolor{resultline}{RGB}{73,104,118}
\definecolor{resultfill}{RGB}{249,251,251}
\newsavebox{\resultbody}
\newenvironment{mainresult}[2]{%
  \par\addvspace{.65\baselineskip}\begingroup
  \setlength{\fboxrule}{.55pt}\setlength{\fboxsep}{10pt}%
  \begin{lrbox}{\resultbody}\begin{minipage}{\dimexpr\linewidth-2\fboxrule-2\fboxsep\relax}
  \setlength{\parindent}{0pt}\setlength{\parskip}{.26\baselineskip}%
  \setlength{\abovedisplayskip}{5pt}\setlength{\belowdisplayskip}{5pt}%
  \setlength{\abovedisplayshortskip}{4pt}\setlength{\belowdisplayshortskip}{4pt}%
  {\color{resultink}\large\bfseries Result #1.\quad #2\par}\ignorespaces
}{\par\end{minipage}\end{lrbox}%
  \noindent\fcolorbox{resultline}{resultfill}{\usebox{\resultbody}}\par
  \endgroup\addvspace{.55\baselineskip}}
\newcommand{\E}{\mathbb E}
\newcommand{\Var}{\operatorname{Var}}
\newcommand{\sd}{\operatorname{sd}}
\newcommand{\dd}{\mathrm d}
\newcommand{\ph}{\varphi}
\newcommand{\Ac}{\mathcal A}
\newcommand{\EE}{\mathcal E}
\newcommand{\FF}{\mathcal F}
\newcommand{\e}{\epsilon}
\newcommand{\st}{\star}

\newcommand{\res}{\operatorname*{Res}}

\allowdisplaybreaks[1]
\hypersetup{pdfauthor={Xingyang Yu},pdftitle={The Riemann Hypothesis (Theorem) Enforces a Sharp Bound on Wormhole Amplitudes}}
\title{The Riemann Hypothesis (Theorem)\texorpdfstring{\protect\footnotemark}{}\\Enforces a Sharp Bound on Wormhole Amplitudes}
\author[1,2]{Xingyang Yu}
\affil[1]{FirstPrinciples, Toronto, Ontario, Canada}
\affil[2]{Department of Physics, Virginia Tech, Blacksburg, Virginia 24061, USA}
\date{December 13, 2026}
\begin{document}
\begingroup
\renewcommand{\thefootnote}{\fnsymbol{footnote}}
\maketitle
\footnotetext{We retain the historical name ``Riemann Hypothesis'' and add ``(Theorem)'' in light of the proof developed by Levent Alp\"oge with Claude~\cite{Alpoge} and OpenAI's subsequent proof of the extended Riemann hypothesis~\cite{OpenAIERH}. Both Lean formalizations have been independently checked~\cite{Sutherland,RubinsteinERH}.}
\endgroup
\setcounter{footnote}{0}

\begin{abstract}\linespread{1.055}\selectfont
We derive a sharp bound on arithmetic modes of the connected two-torus amplitude in ensembles of two-dimensional conformal field theories. In a three-dimensional bulk description where disconnected fillings factorize, the bound applies to a projection of the wormhole amplitude. We study two compact bosons and tune a pair of charged scalars toward the Virasoro threshold. As the gap scale $\lambda$ closes, the leading coefficient of the connected double Mellin transform at $\rho/2$ and $\bar\rho/2$ grows as $\lambda^{\Re\rho-1}$ for each nontrivial Riemann zero $\rho$. The Riemann hypothesis is equivalent to a common upper bound on these coefficients after a fixed normalization in the small-gap limit. For any finite nonempty set of such zeros, we choose positive probabilities so that the one-torus mean matches the full principal part of a reference theory at each selected pole and its conjugate. Precisely these modes saturate the bound. The limiting ratios of their unnormalized coefficients are independent of the ensemble weights. We derive the thermal crossover at two independent temperatures and illustrate the results with five theories. The equivalence with the Riemann hypothesis, the sharp bound and its saturation criterion have been formally verified in Lean~4.
\end{abstract}

\begingroup
\linespread{1.02}\small
\setlength{\parskip}{0.25\baselineskip}
\noindent{\normalsize\bfseries Disclosure of AI use}\par
\noindent
Inspired by the work of Nathan Benjamin and Cyuan-Han Chang on the scalar modular bootstrap~\cite{BC}, Xingyang Yu suspected that the Riemann hypothesis (theorem) might also constrain observables in ensembles of two-dimensional conformal field theories. OpenAI's GPT Astra subsequently derived the constraints studied here. Yu then proposed interpreting the failure of factorization in the two-torus amplitude as a wormhole contribution under the bulk assumptions of Section~\ref{sec:gravity}. Over dozens of discussions, Yu and GPT Astra jointly developed the connection between one-boundary matching and saturation of the bound on the normalized two-boundary amplitude.

GPT Astra performed the numerical calculations, prepared the figures and wrote the Lean formalization using the Lean library that Yu has been developing at FirstPrinciples. Yu verified that the definitions and assumptions underlying each formalized claim faithfully reflect the physical setup of the paper.

Yu designed the structure of the paper. GPT Astra drafted the manuscript and revised it in response to Yu's detailed feedback.
\par
\endgroup

\newpage
\begingroup
\linespread{1.02}\selectfont
\tableofcontents
\par\endgroup
\clearpage
\begingroup
\linespread{1.085}\selectfont
\section{Introduction and main results}\label{sec:intro}

Much of our evidence for a proposed holographic duality comes from comparing gravitational observables with predictions of a microscopic theory. A calculation with one asymptotic boundary may agree with a particular conformal field theory in every measurement we have made. If the gravitational path integral averages over an ensemble of theories, the same agreement can arise through cancellations among its members.

Draw a single CFT and repeat the measurement on two tori, conjugating the second result. The connected amplitude measures the fluctuations about the mean. If the bulk reproduces these moments and disconnected fillings factorize, wormholes account for this amplitude~\cite{MM,MW,CM,CJgravity}. Positivity constrains the moments of any such ensemble~\cite{DILY}.

We construct ensembles in which the measurements that conceal averaging on one boundary give the largest normalized connected signal on two. At any prescribed finite set of arithmetic modes the mean can agree exactly with a fixed reference CFT, even though $\bar Z$ and $Z_\st$ differ. As a spectral gap closes, precisely these modes and their conjugates attain a common upper bound. With the same normalization prescription at every mode, the bound is equivalent to the Riemann hypothesis (RH).

Each mode is labelled by a nontrivial zero $\rho$ of the Riemann zeta function. Write $\tau=x+iy$ and integrate over $x$ to project onto spin zero. For the modular invariant Virasoro reduction $P=\sqrt y\,|\eta|^2 Z$, a pole of the scalar Mellin transform at $s_\rho=\rho/2$ produces a local inverse Mellin term with the power
\begin{equation}\label{phaseintro}
 y^{1-\rho/2}=y^{1-\Re\rho/2}
       \exp\!\left(-\tfrac i2\,\Im\rho\log y\right).
\end{equation}
Higher poles supply powers of $\log y$. The Eisenstein series fixes the possible frequencies~\cite{Harmonic,BC,BCFR}. The overlap with the partition function determines which of them occur. Our one-boundary measurement compares the full principal part at $s_\rho$ with that of the reference.

To compare these modes, we first determine how each grows as the gap closes. Consider two compact bosons. A pair of oppositely charged scalars has dimension $\Delta=(c-1)/12+\lambda r$, with $c=2$. We send $\lambda$ to zero, keeping the ratio $r$ in a compact interval in $(0,\infty)$. Its law $\mu_\lambda$ tends weakly to a probability law $\mu$ with at least two points in its support. We hold the reference CFT fixed. For a zero of multiplicity $m_\rho$, let $K_\rho$ be the coefficient of
$(s-s_\rho)^{-m_\rho}(t-\bar s_\rho)^{-m_\rho}$ in the connected double Mellin transform.

\begin{mainresult}{I}{Scaling of the connected amplitude}
For each fixed zero and every such family of probability laws,
\[
 K_\rho(\lambda)\sim c_\rho\,\lambda^{\Re\rho-1},\qquad c_\rho>0 .
\]
On the critical line the exponent is $-1/2$ at every zero. The coefficient $c_\rho$ can vary by orders of magnitude.
\end{mainresult}

\newpage
The power in Result~I concerns a change of the spectrum. The power in \eqref{phaseintro} concerns a change of temperature. To see their relation, consider the Boltzmann weight of the light pair at the cusp. The Eisenstein functional equation turns it into a contribution to the relative amplitude proportional to
\begin{equation}\label{introturn}
 (\lambda r)^{(\rho-1)/2}
   =(\lambda r)^{-(1-\Re\rho)/2}
      \exp\!\left(\tfrac i2\,\Im\rho\log(\lambda r)\right).
\end{equation}
As the gap closes the amplitude grows and winds around the origin. For one simple zero, three suitably chosen gaps suffice to surround the origin. Positive probabilities can then cancel the mean. For several zeros we must close several polygons using exactly the same probabilities.

\begin{mainresult}{II}{Selective matching at finite gaps}
Choose any finite nonempty set $S$ of nontrivial zeros in the upper half-plane and put $N=\sum_{\rho\in S}m_\rho$. There are $2N+1$ fixed ratios $r_i$ and strictly positive probabilities $p_i(\lambda)$ such that, for every sufficiently small $\lambda>0$, the mean matches the full principal part of the reference at each $s_\rho$ with $\rho\in S$ and at its conjugate. Every individual difference has a pole of full order there. Outside a countable set of scales, the mean difference retains every unselected pole at full order.
\end{mainresult}

We now fix the ensemble family and use the same power of the gap at every zero. Using the scattering coefficient $a_\rho$ and the Mellin factor $B(s_\rho)$ of the light pair, define
\begin{equation}\label{introW}
 W_\rho(\lambda)=\frac{\sqrt\lambda\,K_\rho(\lambda)}{|a_\rho B(s_\rho)|^2},
 \qquad U_\mu=\E_\mu r^{-1/2}.
\end{equation}
We use the same power of $\lambda$ at every zero. On the critical line $\rho=\tfrac12+i\gamma_\rho$, the limiting relative amplitude of a single theory is
\[
 X_\rho(r)=r^{\nu_\rho}=r^{-1/4}e^{i\gamma_\rho\log r/2},
 \qquad \nu_\rho=(\rho-1)/2 .
\]
Changing the zero rotates each amplitude at fixed length. Its mean is $F(\nu_\rho)$, where $F(z)=\E_\mu r^z$. Its mean squared length is $U_\mu$ at every zero.

\begin{mainresult}{III}{A sharp bound equivalent to the Riemann hypothesis}
For any one family in Result~I,
\[
 \mathrm{RH}\quad\Longleftrightarrow\quad
 \limsup_{\lambda\downarrow0} W_\rho(\lambda)\le U_\mu
 \quad\text{for every nontrivial zero }\rho .
\]
An off-line pair would give a divergent $W_\rho$ at the zero on the left. On the critical line the limit equals the variance of $X_\rho$,
\[
 \mathcal W_\rho=\lim_{\lambda\downarrow0}W_\rho(\lambda)
     =U_\mu-|F(\nu_\rho)|^2 .
\]
The ensembles in Result~II can be chosen to saturate the bound precisely at the selected zeros and their conjugates. Ratios of the corresponding unnormalized coefficients have limits independent of the probabilities.
\end{mainresult}

\newpage
\begin{figure}[!ht]
\centering
\includegraphics[width=.965\linewidth]{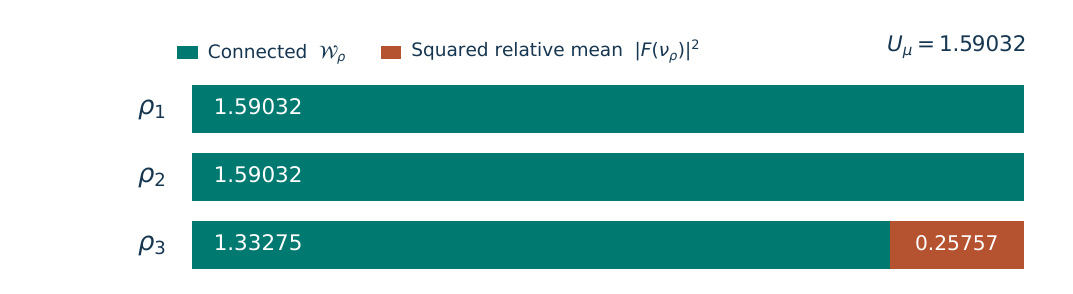}
\caption{The first three zeros for the five theories of Section~\ref{sec:example}. The full length of each bar is $U_\mu$. We match the first two zeros. At the third, a nonzero squared mean accounts for the difference between the connected coefficient and the bound. The bars show limiting values.}\label{fig:balance}
\end{figure}

A zero mean by itself tells us little about a variance. Here the second moment is fixed across the modes. At the first two zeros in Figure~\ref{fig:balance}, the complex amplitudes cancel in the mean and the entire $1.59032$ appears in the connected term. At the third zero, the squared mean accounts for $0.25757$, leaving $1.33275$ in the connected term.

Matching at positive gap and saturation in the limit play different roles. We adjust the probabilities as the theories move to match the reference exactly. Freezing the probabilities at their limiting values preserves the heights in Figure~\ref{fig:balance} but can spoil the matching at positive gap. We will see this explicitly in Table~\ref{tab:check}.

The common bound gives a way to compare two-boundary amplitudes without knowing the ensemble weights. If $\rho,\sigma\in S$, then
\begin{equation}\label{introratio}
 \lim_{\lambda\downarrow0}\frac{K_\rho(\lambda)}{K_\sigma(\lambda)}
       =\left|\frac{a_\rho B(s_\rho)}{a_\sigma B(s_\sigma)}\right|^2 .
\end{equation}
The unnormalized signals at the first two zeros differ by nearly five orders of magnitude. The equality of their normalized heights is a more restrictive statement than a common exponent.

The arithmetic input is the critical line for the Riemann zeta function. Alp\"oge's proof uses theta lifts~\cite{Alpoge}. OpenAI's 145-page treatment~\cite{OpenAIERH}, released with a Lean formalization, uses arithmetic tensor geometry~\cite{OpenAIATG} for the extended Riemann hypothesis for Dedekind zeta functions. Here the number field is $\mathbb Q$. We keep $\Re\rho$ explicit until the step that uses the critical line. In particular the positive matching construction works independently of that input.

Sections~\ref{sec:poles} and~\ref{sec:lattice} define the observables and isolate the light pair. Sections~\ref{sec:scaling} and~\ref{sec:matching} prove the three results. Section~\ref{sec:gravity} discusses the two-boundary interpretation. At fixed temperature all our theories approach the same spectrum, and their fluctuations vanish. Section~\ref{sec:thermal} resolves this apparent tension by following both inverse temperatures down to the scale $\lambda$. Section~\ref{sec:example} tests the predictions with five theories. We close by relating what the thermal profile determines to a test of the bulk preparation. The analytic and numerical checks are described in Appendices~\ref{app:estimates}--\ref{app:numeric}. Appendix~\ref{app:formal} specifies the scope of our Lean formalization.

\par\endgroup
\section{Arithmetic modes of two-dimensional CFTs}\label{sec:poles}

Put the CFT on a circle of circumference $2\pi$. Write $\tau=x+iy$ and $q=e^{2\pi i\tau}$, so that the inverse temperature is $2\pi y$ and $x$ couples to the spin $J=h-\bar h$. We take $c_L=c_R=c=2$ throughout and use
\begin{equation}
 Z(\tau)=\Tr_{\mathcal H}\, q^{L_0-c/24}\bar q^{\bar L_0-c/24},
 \qquad P(\tau)=\sqrt y\,|\eta(\tau)|^2 Z(\tau).
\end{equation}
The Dedekind eta functions remove a tower of Virasoro descendants on each side. The factor $\sqrt y$ restores modular invariance. It is convenient to keep track of two normalizations of the angular integral,
\begin{equation}\label{scalar}
 P_0(y)=\int_{-1/2}^{1/2}P(x+iy)\,\dd x,
 \qquad A(y)=\frac{P_0(y)}{\sqrt y}.
\end{equation}
A scalar primary of positive weights contributes $e^{-2\pi y(\Delta-a)}$ to $A$, where
\begin{equation}
 \Delta=h+\bar h,\qquad a=\frac{c-1}{12}.
\end{equation}
A state approaching $\Delta=a=1/12$ remains separated from the identity by a finite conformal dimension. The small quantity in the Boltzmann factor of the reduced trace is its distance from this threshold.

There is a subtlety for states of vanishing left or right weight \cite{BCFR}. The vacuum character has an extra factor $1-q$ on the left and $1-\bar q$ on the right. In particular the product of the two negative terms contributes a scalar at $(1,1)$. A holomorphic primary of weight one gives another contribution at $(1,1)$ with the opposite sign, from the right vacuum character. The same holds with left and right exchanged. We will count these states explicitly below.

Consider a path of theories $P_\e$ on which the entire zero-charge oscillator sector is common and every other term decays exponentially at the cusp for each $\e>0$. Here $\e$ is the distance of the lowest charged scalar above $a$. Section~\ref{sec:lattice} constructs the path and proves the uniform bounds used below. Fix a reference theory at $\e_\st=1/100$. For the ensemble members we take $\e=\lambda r$, with $r$ in a compact interval $I=[r_-,r_+]\subset(0,\infty)$ and $\lambda r_+<1/20$. Define
\begin{equation}\label{relative}
 H_r=P_{\lambda r}-P_{\e_\st}.
\end{equation}
We suppress the $\lambda$ dependence of $H_r$. The common sector cancels, and for each $\lambda>0$ the difference decays exponentially at the cusp, uniformly in $r$. Our relative observable needs no prescription for the growing vacuum contribution.

We allow a probability measure $\mu_\lambda$ on $I$ with weak limit $\mu$ as $\lambda\downarrow0$. We assume that $\mu$ has more than one point in its support. For example, choose a smooth density $f(\e)$ positive at zero along the path and condition on $r_-\lambda\le\e\le r_+\lambda$. The density of $r$ is then proportional to $f(\lambda r)$ and tends to the uniform density on $I$. Other examples will have finitely many atoms.

To isolate the power \eqref{phaseintro}, consider the Mellin transform
\begin{align}
 M_r(s)&=\int_0^\infty (H_r)_0(y)y^{s-2}\,\dd y \nonumber\\
 &=\int_0^\infty \left(A_{\lambda r}(y)-A_{\e_\st}(y)\right)y^{s-3/2}\,\dd y .
 \label{mellin}
\end{align}
The lower limit causes no difficulty for $\Re s>1$ since $H_r$ is bounded on the upper half-plane by modular invariance. At the upper limit we use the exponential decay just established.

We can continue \eqref{mellin} by viewing the integration strip as a union of copies of $\FF$. Let $\Gamma=\mathrm{PSL}(2,\Z)$ and let $\Gamma_\infty$ be the stabilizer of the cusp. Summing the images of the factor $y^s$ gives
\begin{equation}\label{unfold}
 M_r(s)=\int_{\FF} H_r(\tau)\EE(\tau,s)\,\frac{\dd x\,\dd y}{y^2},
 \qquad \EE(\tau,s)=\sum_{\gamma\in\Gamma_\infty\backslash\Gamma}
                 (\Im\gamma\tau)^s .
\end{equation}
We use a bilinear pairing here. In the initial half-plane we may unfold with absolute values, and elsewhere the right hand side defines the continuation. The constant Fourier mode and functional equation of the Eisenstein series are \cite{Zagier,Harmonic}
\begin{align}
 \EE_0(y,s)&=y^s+\ph(s)y^{1-s},&
 \EE(\tau,s)&=\ph(s)\EE(\tau,1-s),\label{scattering}\\
 \ph(s)&=\frac{\Lambda(1-s)}{\Lambda(s)},&
 \Lambda(s)&=\pi^{-s}\Gamma(s)\zeta(2s).
\end{align}
Consequently $M_r(s)=\ph(s)M_r(1-s)$. The reflected argument allows us to study the coefficient of a high-temperature power using a low-temperature estimate.

Let $\rho$ be a nontrivial zero of $\zeta$ of multiplicity $m_\rho$, and put
\begin{equation}\label{zero}
 s_\rho=\frac{\rho}{2},\qquad \nu_\rho=s_\rho-\frac12,\qquad
 a_\rho=\lim_{s\to s_\rho}(s-s_\rho)^{m_\rho}\ph(s).
\end{equation}
The numerator of $\ph$ is finite and nonzero there since $\Re(2-\rho)>1$. Thus $a_\rho\ne0$. The reflected Eisenstein series is regular at $1-s_\rho$, where the coefficient $\ph(1-s_\rho)$ vanishes. Defining the relative overlap $J_\rho(r)$ by the reflected integral, we obtain
\begin{equation}\label{laurent}
 J_\rho(r)=M_r(1-s_\rho),\qquad
 \lim_{s\to s_\rho}(s-s_\rho)^{m_\rho}M_r(s)=a_\rho J_\rho(r).
\end{equation}

To read off the spectral contribution, take the principal part of $M_r$ at $s_\rho$ to be $\sum_{j=1}^m c_{-j}(s-s_\rho)^{-j}$. Its contribution under local Mellin inversion is
\begin{equation}\label{localinverse}
 \res_{s=s_\rho}\left[M_r(s)y^{1-s}\right]
 =y^{1-s_\rho}\sum_{j=1}^m c_{-j}\frac{(-\log y)^{j-1}}{(j-1)!}.
\end{equation}
For the relative trace $A$ we divide this expression by $\sqrt y$. We will call the mode visible at full order when $J_\rho(r)\ne0$. For a simple zero this is precisely a nonzero residue. For a multiple zero the coefficient in \eqref{laurent} measures the highest logarithm. Our statements concern these local Laurent coefficients and require no summation over zeros or global shift of an inversion contour.

We now draw $r$ once and place the same CFT on both tori. Before taking either transform we integrate over the two angular variables independently. Thus we select spin zero on each boundary. A single angular integral with opposite angles on the two tori would instead select equal spins. Write $\delta_\nu f=f-\E_\nu f$ and $\Var_\nu f=\E_\nu|\delta_\nu f|^2$ for any probability law $\nu$. The double Mellin transform of the connected product is
\begin{equation}\label{conn}
 C_\lambda(s,t)=\E_{\mu_\lambda}\!\left[M_r(s)M_r(t)\right]
       -\E_{\mu_\lambda}M_r(s)\,\E_{\mu_\lambda}M_r(t).
\end{equation}
In the convergence region this follows by applying \eqref{mellin} to each temperature. The reference cancels before the transforms. Independent draws would give $C_\lambda=0$.

For comparison, a partial trace in the SymTFT example of Torres and Yu~\cite[Eq.~(4.23)]{TorresYu} gives $k^{-1}\sum_{a=0}^{k-1}|Z_a|^2$. The same label appears in both factors, as in the first term of \eqref{conn} at $t=\bar s$. In our case the common index is sampled from $\mu_\lambda$. The second term of \eqref{conn} subtracts the squared mean on this slice.

The scalar trace is real, so $M_r(\bar u)=\overline{M_r(u)}$. We extract the coefficient of highest possible order in both variables by taking
\begin{align}
 K_\rho(\lambda)&=\lim_{s,u\to s_\rho}
 (s-s_\rho)^{m_\rho}\overline{(u-s_\rho)^{m_\rho}}\,C_\lambda(s,\bar u)
 \nonumber\\
 &=|a_\rho|^2\Var_{\mu_\lambda}J_\rho .
 \label{variance}
\end{align}
For fixed $\lambda>0$, the functional equation and exponential decay bound $(s-s_\rho)^{m_\rho}M_r(s)$ uniformly in $r$ on a sufficiently small disk. Thus we may take the limit inside the expectation. The second line follows from \eqref{laurent}. To see what this detects, consider two theories with probabilities $p$ and $1-p$. Their contribution is exactly $|a_\rho|^2p(1-p)|J_\rho(r_1)-J_\rho(r_2)|^2$. A vanishing mean amplitude places no requirement that the two amplitudes agree.

\section{A solvable family near the Virasoro threshold}\label{sec:lattice}

\subsection{The lattice path and the isolated pair}

We would like to move a single scalar dimension while keeping every other charged state a finite distance above $a$. For two compact bosons this is a question about short vectors in a lattice. Start with the bilinear form $p_L\cdot p'_L-p_R\cdot p'_R$ on $\R^{2,2}$ and take
\begin{equation}\label{lattice}
 D=\left\{p\in\Z^4\ \bigg|\ \sum_{i=1}^4p_i\in2\Z\right\},
 \qquad L=D\cup(D+v),\qquad v=\tfrac12(1,1,1,1).
\end{equation}
The lattice $D$ is even and has covolume two. Since $v$ is null, pairs integrally with $D$, and obeys $2v\in D$, adjoining $v$ gives an even lattice of covolume one. Thus $L$ defines a Narain theory \cite{NSW}.

Write $k=p_L+p_R$ and $\ell=p_L-p_R$ in the original lattice. A boost in each of the two planes takes the momenta to
\begin{equation}
 p'_{L,j}=\frac12\left(\frac{k_j}{\sqrt{z_j}}+\sqrt{z_j}\,\ell_j\right),
 \qquad
 p'_{R,j}=\frac12\left(\frac{k_j}{\sqrt{z_j}}-\sqrt{z_j}\,\ell_j\right).
\end{equation}
The resulting lattice operators have
\begin{equation}\label{charges}
 \Delta=\frac14\sum_{j=1}^2\left(\frac{k_j^2}{z_j}+z_j\ell_j^2\right),
 \qquad J=\frac12\sum_{j=1}^2 k_j\ell_j .
\end{equation}
The boosts change the dimension continuously and preserve the integral spin. We choose the exactly marginal path
\begin{equation}\label{path}
 z_1=a+\e,\qquad z_2=\frac9{20}-\e,\qquad 0<\e<\frac1{20}.
\end{equation}
The pair $k=0$, $\ell=(\pm2,0)$ belongs to $D$ and has $J=0$, $\Delta=a+\e$. Charge conjugation requires both members of this pair.

To see why we chose \eqref{path}, consider the remaining vectors. Both $k$ and $\ell$ are integral in either coset. Any nonzero component of $k$ costs at least $1/(4\max_j z_j)\ge 5/9$ in dimension. At $k=0$ both components of $\ell$ are even in $D$. Apart from the origin and our pair, their dimension is at least $\min(4z_1,z_2)$. In $D+v$ both components of $\ell$ are odd at $k=0$, so that the smallest possible dimension is
\begin{equation}
 \frac{z_1+z_2}{4}=\frac{2}{15}=a+\frac1{20}.
\end{equation}
Keeping the sum of the two moduli fixed holds this potential competitor in place. The bounds extend to $\e=0$, an ordinary interior point of moduli space.

A nonzero chiral charge has $k_j=\pm z_j\ell_j$ with the same choice of sign in all occupied coordinates. Its spin magnitude is at least $1/(2\max_j z_j)>1$. Hence only the two oscillator currents of each chirality can contribute the negative terms discussed above. If $S_\e$ denotes the unsigned scalar Virasoro primary trace including the identity, we find
\begin{equation}\label{signed}
 A_\e(y)-S_\e(y)=(1-2-2)e^{-2\pi(2-a)y}.
\end{equation}
The correction is independent of the theory. All differences and connected fluctuations below therefore have the same value for $A$ and $S$.

The two free bosons contribute $|\eta|^{-4}$ to $Z$. The Virasoro reduction leaves one oscillator factor,
\begin{equation}\label{partition}
 P_\e(\tau)=\frac{\sqrt y}{|\eta(\tau)|^2}
 \sum_{p\in L}\exp\left(-2\pi y\Delta_\e(p)+2\pi ixJ(p)\right).
\end{equation}
For comparison, removing both current algebra towers gives $y$ times the lattice sum. The latter reduction admits a particularly simple factorization of the Eisenstein overlap in terms of the two torus moduli \cite{Harmonic}. We retain the oscillator factor throughout.

At a point $x'+iY$ in the standard fundamental domain $\FF$, \eqref{partition} gives
\begin{equation}\label{split}
 P_\e(x'+iY)=\frac{\sqrt Y}{|\eta(x'+iY)|^2}
         +2\sqrt Y\,e^{-2\pi\e Y}+R_\e(x'+iY).
\end{equation}
The first term contains the entire zero-charge sector. The second contains just the two lattice ground states. Oscillator excitations of this pair belong to $R_\e$. Both $R_\e$ and its first gap derivative are bounded uniformly down to $\e=0$ and decay exponentially at large $Y$, as we show in Appendix~\ref{app:estimates}. The corresponding derivative of the second term grows like $Y^{3/2}$ at $\e=0$. This distinction will be important in both calculations.

The usual Narain average uses the Zamolodchikov measure on the full moduli space~\cite{MW,Narain,CM}. In the symmetry topological field theory (SymTFT) construction of~\cite[Eqs.~(4.160)--(4.161)]{YuNarain}, Haar measure on $O(c,c;\R)$ induces this volume form on the space of compact topological boundary conditions. At $c=2$ the moduli space has finite volume, but the integral of the genus-one partition function diverges~\cite{MW}. Finite ensembles also arise from codes~\cite{ADS}. Here we choose $\mu_\lambda$ directly on the path \eqref{path}.

\subsection{The reflected overlap and poles of a single theory}

We now compute how large the difference between two amplitudes can be. Take $s$ in a closed disk in the strip $0<\Re s<1/2$ and evaluate \eqref{unfold} at $1-s$. The compact part of $\FF$ contributes a bounded function as $\lambda\to0$. The reference and the remainder in \eqref{split} are also bounded after integration. The only possible growth comes from the light pair in $Y\ge1$. In this region we integrate over a full period, and the pair has zero spin. Its contribution is exactly
\begin{equation}\label{incoming}
 2\int_1^\infty e^{-2\pi\lambda rY}
 \left(Y^{-1/2-s}+\ph(1-s)Y^{s-3/2}\right)\dd Y.
\end{equation}
The reflected power is integrable even at $\lambda=0$. It would be incorrect to drop it throughout the disk on the grounds that its coefficient vanishes at the center $s_\rho$. We need to control derivatives when a zero has multiplicity greater than one.

In the first term we may move the lower limit to zero at a bounded cost. Rescaling the integration variable to $2\pi\lambda rY$ now gives
\begin{equation}\label{wall}
 \boxed{\displaystyle
 M_r(1-s)=B(s)(\lambda r)^{s-1/2}+D_\lambda(s,r),\qquad
 B(s)=2(2\pi)^{s-1/2}\Gamma\!\left(\tfrac12-s\right).}
\end{equation}
The error $D_\lambda$ is holomorphic in $s$ and bounded on each such disk uniformly in $r$ and small $\lambda$ (Appendix~\ref{app:estimates}). The gamma function has no zeros, so $B(s)$ is nonzero throughout the strip. The growth of a single amplitude comes from a range of heights of order $1/(\lambda r)$, far up the cusp.

Benjamin and Chang~\cite{BC} discussed possible vanishing residues. The converse below Eq.~(1.10) of~\cite{BCFR} requires a nonzero coefficient in some theory for each zero. Perlmutter~\cite[App.~D]{EP} studied the survival of zeta poles for irrational Virasoro theories. Our example has currents. We can nevertheless exhibit one and the same compact theory with every pole in a fixed Virasoro reduction. This requires a prescription for the growing term in \eqref{split}. We fix the same modular invariant subtraction along the entire path,
\begin{equation}\label{eq:geom-single}
 Y(\tau)=\max_{\gamma\in\Gamma}\Im(\gamma\tau),\qquad
 Q(\tau)=\frac{Y(\tau)}{\sqrt y\,|\eta(\tau)|^2},\qquad
 \widehat P_\e=P_\e-Q .
\end{equation}
The maximum is attained by a representative in $\FF$. Both $Y$ and $\sqrt y\,|\eta|^2$ are modular invariant. On $\FF$ we have $Y=y$, so $Q$ removes the entire zero-charge oscillator sector of \eqref{partition}, including the identity. The lattice and the spectrum of the CFT are unchanged.

For each gap on \eqref{path}, $\widehat P_\e$ decays exponentially at the cusp. We can therefore define its scalar Mellin transform for $\Re s>1$ and continue it by the same bilinear pairing as in \eqref{unfold},
\begin{equation}\label{eq:geom-transform}
 \widehat M_\e(s)
 =\int_0^\infty (\widehat P_\e)_0(y)y^{s-2}\,\dd y
 =\int_\FF \widehat P_\e(\tau)\EE(\tau,s)\,\frac{\dd x\,\dd y}{y^2}.
\end{equation}

\begin{theorem}\label{thm:single}
There is a countable set $\mathcal D\subset(0,1/20)$ such that for every gap $\e\in(0,1/20)\setminus\mathcal D$ on the path \eqref{path}, the transform $\widehat M_\e$ of this one CFT has a pole of order exactly $m_\rho$ at $s_\rho=\rho/2$ for every nontrivial zero $\rho$ of $\zeta$.
\end{theorem}

\begin{proof}
Fix $\rho$ and write $f_\rho(\e)=\widehat M_\e(1-s_\rho)$. Since the subtraction is common to all gaps,
\begin{equation}\label{eq:geom-relative}
 M_r(s)=\widehat M_{\lambda r}(s)-\widehat M_{\e_\st}(s).
\end{equation}
The reference term is finite at the reflected point. Setting $r=1$ and $\lambda=\e$ in \eqref{wall} gives
\begin{equation}\label{eq:geom-incoming}
 f_\rho(\e)=B(s_\rho)\e^{\nu_\rho}+O_\rho(1)
 \qquad(\e\downarrow0).
\end{equation}
Its magnitude tends to infinity since $B(s_\rho)\ne0$ and $\Re\nu_\rho<0$. By Appendix~\ref{app:estimates}, $f_\rho$ is real analytic on the open gap interval. Its zeros there are isolated. Let $\mathcal D$ be the union of these zero sets over the countably many distinct $\rho$. For $\e\notin\mathcal D$, the functional equation gives
\begin{equation}\label{eq:geom-order}
 \lim_{s\to s_\rho}(s-s_\rho)^{m_\rho}\widehat M_\e(s)
 =a_\rho f_\rho(\e)\ne0
\end{equation}
at every zero, which proves the asserted pole orders.
\end{proof}

The proof uses neither the critical line nor simplicity of the zeros. The gap at which the leading term in \eqref{eq:geom-incoming} dominates may depend on $\rho$. In particular, we have not singled out a numerical gap such as $\e_\st$ for which all poles are present.

The exceptional set for an individual theory can depend on the subtraction. Identifying $\widehat M_\e$ with the amplitude in another prescription would require a separate comparison. A common subtraction cancels from \eqref{eq:geom-relative} and from the connected product. Applying the same argument to $f_\rho(\e)-f_\rho(\e_\st)$ gives full order at all zeros for one and the same comparison outside a countable set of gaps.

\section{The critical line and connected fluctuations}\label{sec:scaling}

For a fixed zero $\rho$, the leading coefficient of the relative amplitude is $a_\rho J_\rho(r)$. We will need its mean as well as its variance. Introduce the entire moment function
\begin{equation}\label{momdef}
 F(z)=\int_I r^z\,\dd\mu(r),\qquad r^z=\exp(z\log r).
\end{equation}
Compact support away from zero justifies differentiation to every order. This simple analytic function will enter both the matching equations and the thermal correlations.

\begin{theorem}[Connected scaling]\label{thm:scaling}
For any family of probability laws in Section~\ref{sec:poles} and each nontrivial zero $\rho$,
\begin{equation}\label{power}
 \lim_{\lambda\downarrow0}\lambda^{1-\Re\rho} K_\rho(\lambda)
   =|a_\rho B(s_\rho)|^2\Var_\mu\!\left(r^{\nu_\rho}\right)>0 .
\end{equation}
The normalized one-torus coefficient obeys
\begin{equation}\label{meanlimit}
 \lim_{\lambda\downarrow0}
 \frac{\E_{\mu_\lambda}J_\rho(r)}{B(s_\rho)\lambda^{\nu_\rho}}
    = F(\nu_\rho).
\end{equation}
\end{theorem}

\begin{proof}
After division by $B(s_\rho)\lambda^{\nu_\rho}$ the error in \eqref{wall} is
$O_{\rho,I}(\lambda^{(1-\Re\rho)/2})$ uniformly in $r$. The normalized overlap therefore tends uniformly to $r^{\nu_\rho}$. Its squared absolute value also converges uniformly. Weak convergence gives the limits of both moments. Taking the variance in \eqref{variance} proves \eqref{power}, since $|\lambda^{\nu_\rho}|^2=\lambda^{\Re\rho-1}$. Finally, $|r^{\nu_\rho}|$ decreases strictly on $I$, so the limiting random variable takes distinct values at any two distinct support points.
\end{proof}

The strict positivity in \eqref{power} lets us detect a zero to the left of the critical line using only an upper bound. A limiting law supported at one point would lose this property.

\begin{corollary}[Upper bound criterion for the Riemann hypothesis]\label{thm:criterion}
Fix any one family as in Theorem~\ref{thm:scaling} and put $U_\mu=F(-1/2)$. Then
\begin{equation}\label{criterion}
 \mathrm{RH}\quad\Longleftrightarrow\quad
 \limsup_{\lambda\downarrow0}
 \frac{\sqrt\lambda\,K_\rho(\lambda)}{|a_\rho B(s_\rho)|^2}
 \le U_\mu\quad\text{for every nontrivial zero }\rho .
\end{equation}
\end{corollary}
\begin{proof}
Under RH, \eqref{power} gives a limit equal to $\Var_\mu(r^{\nu_\rho})\le\E_\mu |r^{\nu_\rho}|^2=U_\mu$.
Conversely, if RH fails, the functional equation pairs a zero off the line with its reflection $1-\bar\rho$. Choose the member $\rho$ with $\Re\rho<1/2$. By \eqref{power} the quotient in \eqref{criterion} is asymptotic to $\lambda^{\Re\rho-1/2}\Var_\mu(r^{\nu_\rho})$, which diverges. Even pointwise boundedness at every zero therefore implies RH.
\end{proof}

To determine when the bound is attained, retain the disconnected product. Write
\begin{equation}\label{normfinite}
 W_\rho(\lambda)=\frac{\sqrt\lambda\,K_\rho(\lambda)}{|a_\rho B(s_\rho)|^2},
 \qquad
 D_\rho(\lambda)=
 \frac{\sqrt\lambda\,|\E_{\mu_\lambda} J_\rho|^2}{|B(s_\rho)|^2}.
\end{equation}
The scattering factor cancels in $D_\rho$. At every positive scale we have
\begin{equation}\label{totalfinite}
 W_\rho(\lambda)+D_\rho(\lambda)
     =\frac{\sqrt\lambda}{|B(s_\rho)|^2}\,\E_{\mu_\lambda}|J_\rho|^2 .
\end{equation}

\begin{theorem}[Common bound]\label{thm:bound}
On the critical line, the limit $\W_\rho=\lim_{\lambda\downarrow0}W_\rho(\lambda)$ satisfies
\begin{equation}\label{balance}
 \boxed{\quad \W_\rho+|F(\nu_\rho)|^2=U_\mu,\qquad
  \nu_\rho=-\tfrac14+\tfrac i2\gamma_\rho,\qquad U_\mu=F(-\tfrac12).\quad}
\end{equation}
In particular $0<\W_\rho\le U_\mu$, with equality at the upper bound precisely when $F(\nu_\rho)=0$.
\end{theorem}
\begin{proof}
Since $|\lambda^{\nu_\rho}|^2=\lambda^{-1/2}$, the limit of $D_\rho(\lambda)$ is $|F(\nu_\rho)|^2$ by \eqref{meanlimit}. The second moment on the right of \eqref{totalfinite}, with its prefactor, tends to $\E_\mu |r^{\nu_\rho}|^2=\E_\mu r^{-1/2}$. Positivity follows from \eqref{power}.
\end{proof}

The variance identity \eqref{totalfinite} alone leaves the second moment uncontrolled as the gap closes. Using a different power $\lambda^{1-\Re\rho}$ at each zero would give the total $F(\Re\rho-1)$. In \eqref{criterion} the power is fixed in advance. For a fixed ensemble the same bound applies to all zeta zeros in the critical strip. Its value depends on the limiting law.

For example, a uniform limiting law on $[b,1]$, $0<b<1$, gives
\begin{equation}\label{flat}
 F_b(z)=\frac{1-b^{1+z}}{(1-b)(1+z)},\qquad
 U_\mu=\frac{2}{1+\sqrt b}.
\end{equation}
Here $F_b(-1)$ is defined by continuity. Since $|b^{1+\nu_\rho}|<1$, no frequency saturates the bound. Yet $|F_b(\nu_\rho)|$ tends to zero as $|\gamma_\rho|\to\infty$. This example separates attainment at an individual zero from the supremum over all zeros. All our small-gap limits are pointwise in $\rho$.

\section{Selective matching and saturation}\label{sec:matching}

\subsection{Positive probabilities and the matching conditions}

We have two distinct requirements. We want to cancel the relative mean exactly at positive gap, including every coefficient in a multiple pole. We also want to prescribe the zeros at which the limiting connected coefficient reaches its upper bound. The first requirement constrains the probabilities at every scale. The second constrains their limits.

Suppose first that $\rho$ is simple and $\Im\rho>0$. To remove the pole from the mean of $M_r$ we must solve one complex equation with positive real probabilities. By \eqref{wall}, the common growth and phase of all the overlaps can be divided out. Define
\begin{equation}\label{unit}
 U_\lambda(s,r)=\frac{M_r(1-s)}{B(s)\lambda^{s-1/2}}.
\end{equation}
At $s_\rho$ this quantity tends to $r^{-\alpha+i\beta}$, where $\alpha=(1-\Re\rho)/2>0$ and $\beta=\Im\rho/2>0$. For three theories choose
\begin{equation}\label{triangle}
 r_j=\exp\left(-\frac{2\pi j}{3\beta}\right),\qquad
 w_j=\frac{r_j^\alpha}{\sum_{k=0}^2 r_k^\alpha},\qquad j=0,1,2 .
\end{equation}
The three vectors $w_jr_j^{-\alpha+i\beta}$ have equal lengths and phases separated by $2\pi/3$. They sum to zero. Multiplication by $r_j^\alpha$ compensates for the larger amplitude of the theory closer to threshold.

At finite $\lambda$ the other states of the CFT also contribute. Write $u_j=U_\lambda(s_\rho,r_j)$ and let $[z,w]=\Im(\bar z w)$ denote the oriented area spanned by two complex numbers. The exact solution with unit total mass is
\begin{equation}\label{areas}
 p_j(\lambda)=\frac{[u_{j+1},u_{j+2}]}
 {[u_1,u_2]+[u_2,u_0]+[u_0,u_1]},
 \qquad j\ \text{mod}\ 3 .
\end{equation}
Indeed the cyclic sum of $u_j[u_{j+1},u_{j+2}]$ vanishes identically. All three areas have the same nonzero sign in the limit, and hence also for sufficiently small $\lambda$. The probabilities approach \eqref{triangle}. The three amplitudes remain distinct, so their variance is positive.

This argument explains the freedom to remove one frequency. It does not tell us whether some other frequency has been removed inadvertently. It also leaves open how to match more than one zero with the same set of probabilities.

Let $S$ be a finite nonempty set of distinct nontrivial zeros in the upper half-plane. Write $N=\sum_{\rho\in S}m_\rho$. We call a zero unselected if it belongs to neither $S$ nor $\bar S$.

\begin{theorem}[Selective matching and saturation]\label{thm:match}
There exist $2N+1$ distinct ratios $0<r_i\le1$, a scale $\lambda_0>0$, and positive real analytic probabilities $p_i(\lambda)$ on $(0,\lambda_0)$ with strictly positive limits at zero, such that the following statements hold for the theories \eqref{path} with gaps $\lambda r_i$.
\begin{enumerate}
 \item For every $0<\lambda<\lambda_0$ the mean $\sum_i p_i(\lambda)M_{r_i}(s)$ is regular at $s_\rho$ for $\rho\in S\cup\bar S$. Each relative transform $M_{r_i}$ has a pole of order $m_\rho$ there and $K_\rho(\lambda)>0$.
 \item Outside a single countable set of scales in $(0,\lambda_0)$, each $M_{r_i}$ has full pole order and $K_\rho(\lambda)>0$ at every nontrivial zero. The relative mean has full pole order at every unselected zero.
 \item On the critical line the limiting law $\mu=\sum_i w_i\delta_{r_i}$, with $w_i=\lim_{\lambda\downarrow0}p_i(\lambda)$, satisfies
 \begin{equation}\label{selective}
   \W_\rho=U_\mu\quad(\rho\in S),\qquad
   \W_\sigma<U_\mu\quad(\Im\sigma>0,\ \sigma\notin S).
 \end{equation}
\end{enumerate}
\end{theorem}

We first choose the ratios and then fix a compact positive interval $I$ containing them. The construction need not fit inside an arbitrarily prescribed narrow interval. We make no claim of minimality for the number of theories. Regularity of the relative mean says that the averaged principal part agrees with that of the reference whenever the same linear subtraction is used for the absolute traces. The reference can itself carry a nonzero amplitude.

For a zero of order $m_\rho$, cancellation of the highest Laurent coefficient leaves up to $m_\rho-1$ further conditions. The functional equation gives the exact criterion
\begin{equation}\label{jets}
 \sum_i p_i(\lambda)\,
          \partial_s^j U_\lambda(s_\rho,r_i)=0,\qquad
 \rho\in S,\quad 0\le j<m_\rho .
\end{equation}
In fact, multiplying the mean by $(s-s_\rho)^{m_\rho}$ leaves the mean of $U_\lambda$ times a holomorphic function nonvanishing at $s_\rho$. Regularity requires a zero of order at least $m_\rho$ in this product. The real probabilities ensure the conjugate conditions automatically.

\subsection{The limiting simplex and its deformation}

We can now see why the disk estimate in \eqref{wall} matters. It implies $U_\lambda(s,r)\to r^{s-1/2}$ uniformly on a circle about each $s_\rho$. By Cauchy's formula the vector of derivatives in \eqref{jets}, with real and imaginary parts separated, converges to
\begin{equation}\label{curve}
 v(r)=\left(r^{\nu_\rho}(\log r)^j\right)_{\rho\in S,\ 0\le j<m_\rho}
       \ \in\C^N\simeq\R^{2N}.
\end{equation}
Taking the derivatives after dividing out the common factor in \eqref{unit} removes the growing powers of $\log\lambda$ from the limiting equations.

The problem has become geometric. We want a simplex with vertices on \eqref{curve} and the origin strictly inside. It is useful to allow $r$ to get very small at this step, before fixing the ratios. As $r=e^{-T}$ decreases, every real linear combination of the coordinates with nonzero coefficients takes both signs. To see this, keep the fastest growing exponential in $T$ and then the highest power of $T$ multiplying it. Its coefficient is a nonzero trigonometric polynomial with zero mean. This rules out a supporting hyperplane through the origin.

Appendix~\ref{app:geometry} completes this argument and shows how to move one vertex while avoiding the countably many additional cancellations. The result gives $d+1$ fixed ratios, $d=2N$, with an invertible matrix and positive weights satisfying
\begin{equation}\label{weights}
 V=\begin{pmatrix}v(r_1)&\cdots&v(r_{d+1})\\
                  1&\cdots&1\end{pmatrix},\qquad
 Vw=e_{d+1},\qquad
 \sum_i w_i r_i^{\nu_\sigma}\ne0\quad\text{for every unselected }\sigma .
\end{equation}
Here $e_{d+1}$ is the last coordinate vector. Crucially we choose the ratios only once.

Replace $v(r_i)$ in $V$ by the vector on the left of \eqref{jets} for a single member, before multiplication by $p_i$. Call the resulting matrix $V_\lambda$. Since $V_\lambda\to V$, we can solve
\begin{equation}\label{exactweights}
 p(\lambda)=V_\lambda^{-1}e_{d+1}
\end{equation}
throughout a sufficiently small positive interval. The solution tends to $w$, so every entry remains positive, and the last row fixes their sum. The entries are real analytic at positive $\lambda$. The exact equations \eqref{jets} now follow for the full partition functions, including the gapped charges and the reference.

For a fixed zero, the normalized individual overlaps tend to $r_i^{\nu_\rho}$. They are nonzero with pairwise distinct magnitudes in the limit. For the finitely many selected points we can shrink the common interval until all individual overlaps are nonzero and distinct. Equation~\eqref{variance} then gives the first part of Theorem~\ref{thm:match}.

At any unselected $\sigma$, the last condition in \eqref{weights} makes the normalized mean nonzero for all sufficiently small scales, with an interval that may depend on $\sigma$. This mean, each individual overlap and every pairwise difference are real analytic on the original common interval. None is identically zero there. Removing the discrete zero sets of these functions and taking the union over $\sigma$ costs only countably many scales. This proves the second part of the theorem.

To prove part~3, use $j=0$ in the first $d$ rows of \eqref{weights}. They give $F(\nu_\rho)=0$ for every $\rho\in S$. The last condition in \eqref{weights} gives $F(\nu_\sigma)\ne0$ for every unselected zero. Substitution into \eqref{balance} proves both assertions of \eqref{selective}. The strict inequalities are individual. There is no assertion of a uniform separation over the infinitely many other zeros. This completes the proof of Theorem~\ref{thm:match}.

To track the individual CFTs, enlarge the exceptional set of scales in part~2 by $\bigcup_i\{\lambda:\lambda r_i\in\mathcal D\}$, with $\mathcal D$ from Theorem~\ref{thm:single}. The ratios are fixed and positive, so this adds only countably many scales. At any remaining scale every $\widehat M_{\lambda r_i}$ has full pole order at every zero. At the selected zeros their average has exactly the principal part of $\widehat M_{\e_\st}$, which may itself be nonzero. The relative matching in part~1 holds throughout the original interval.

\begin{corollary}[Ratio of selected coefficients]\label{cor:ratio}
For any $\rho,\sigma\in S$ on the critical line the two leading connected coefficients obey
\begin{equation}\label{ratio}
 \lim_{\lambda\downarrow0}\frac{K_\rho(\lambda)}{K_\sigma(\lambda)}
  =\frac{|a_\rho B(s_\rho)|^2}{|a_\sigma B(s_\sigma)|^2}.
\end{equation}
\end{corollary}
\begin{proof}
Both normalized limits equal the same strictly positive $U_\mu$. Dividing \eqref{normfinite} for the two zeros cancels $\sqrt\lambda$, and taking the limit cancels $U_\mu$.
\end{proof}

The right hand side requires neither the gap ratios nor the probabilities. For a simple zero one can evaluate it using
\begin{equation}\label{asimple}
 a_\rho=\frac{\pi^{s_\rho}\Lambda(1-s_\rho)}
                 {2\Gamma(s_\rho)\zeta'(\rho)} .
\end{equation}
The definition \eqref{zero} applies to every multiplicity. In particular \eqref{ratio} compares the coefficients of highest pole order, which can be different orders at the two zeros.

It is important that the converse in \eqref{selective} refers to the construction above. For a general family a vanishing limiting moment kills only the leading asymptotic mean. Keeping the weights equal to $w_i$ leaves the same limiting $\W_\rho$ but can spoil exact matching at every positive scale. Even at one fixed scale a vanishing highest coefficient alone need not remove a multiple pole. Equation~\eqref{jets} supplies the missing conditions.

One can bound the error in \eqref{ratio} even without a rate of convergence for $p_i(\lambda)$. At $s=s_\rho$, the factor $\ph(1-s_\rho)$ in \eqref{incoming} vanishes exactly. After subtracting the leading power, the integral over $0<Y<1$ in Appendix~\ref{app:estimates} has a bounded first gap derivative. The same holds for the compact part of the domain and the gapped remainder. The reference is fixed. It follows that for a constant $d_\rho$ independent of $r$,
\begin{equation}\label{onecorrection}
 J_\rho(r)=B(s_\rho)(\lambda r)^{\nu_\rho}+d_\rho+O_{\rho,I}(\lambda).
\end{equation}
This estimate at the center of the disk suffices here. It makes no claim about derivatives in $s$.

On the critical line, centering kills $d_\rho$ and the normalized error is $O_{\rho,I}(\lambda^{5/4})$. At a selected zero $\E_{\mu_\lambda}J_\rho=0$, so
\begin{align}
 W_\rho(\lambda)
 &=\E_{\mu_\lambda} r^{-1/2}
       -|\E_{\mu_\lambda}r^{\nu_\rho}|^2+O_{\rho,I}(\lambda^{5/4})\nonumber\\
 &=\E_{\mu_\lambda}r^{-1/2}
        -\sqrt\lambda\,|d_\rho/B(s_\rho)|^2+O_{\rho,I}(\lambda^{5/4}).
 \label{firstcorr}
\end{align}
The second line follows by averaging \eqref{onecorrection} before dividing by $B(s_\rho)\lambda^{\nu_\rho}$. The first term still depends on the moving probabilities but is common to both selected zeros and bounded away from zero. With $R_{\rho\sigma}$ the right hand side of \eqref{ratio}, division gives
\begin{equation}\label{rateratio}
 \frac{K_\rho(\lambda)}{R_{\rho\sigma}K_\sigma(\lambda)}-1
   =\frac{|d_\sigma/B(s_\sigma)|^2-|d_\rho/B(s_\rho)|^2}
          {U_\mu}\sqrt\lambda+o(\sqrt\lambda).
\end{equation}
Thus the ratio can be well approximated even while the individual normalized coefficients are still changing with the probabilities.

\section{Arithmetic information in three-dimensional wormholes}\label{sec:gravity}

Let $\mathcal L_\rho$ denote Virasoro reduction, scalar projection, Mellin transformation and extraction of the coefficient of order $-m_\rho$ at $s_\rho$. We apply this linear operation to differences of partition functions. At each selected zero and every sufficiently small positive gap scale,
\begin{equation}\label{relmeasurement}
 \mathcal L_\rho[\bar Z-Z_\st]=0,\qquad
 \mathcal L_\rho[Z_{\lambda r_i}-Z_\st]=a_\rho J_\rho(r_i)\ne0 .
\end{equation}
The fixed reference $Z_\st=Z_{\e_\st}$ can lie outside the ensemble. The selected principal parts alone cannot distinguish $\bar Z$ from $Z_\st$. The low-temperature scalar trace can. For $\lambda r_+<\e_\st$, the average contains a lighter charged pair with positive weight.

On two tori let
\begin{equation}\label{boundaryproduct}
 \mathcal G_\lambda(\tau_1,\tau_2)=
 \E_{\mu_\lambda}\!\left[Z_{\lambda r}(\tau_1)Z_{\lambda r}(\tau_2)\right]
 -\bar Z(\tau_1)\bar Z(\tau_2).
\end{equation}
The first term uses one CFT on both tori. The second uses independent draws. If a normalized bulk path integral reproduces these moments and disconnected fillings give the product of means, the sum over fillings joining the boundaries equals $\mathcal G_\lambda$. For rational free bosons, Raeymaekers and Rossi~\cite[Eq.~(1.2)]{RR} use this covariance to constrain the weights. Here one-boundary matching fixes the weights in our construction. The resulting bulk prediction is
\begin{equation}\label{projectedbulk}
  (\mathcal L_\rho\otimes\mathcal L_{\bar\rho})\,\mathcal G_\lambda
   =K_\rho(\lambda).
\end{equation}
To implement the left side, replace $Z$ by $Z-Z_\st$ in both terms of \eqref{boundaryproduct} before transforming. All terms involving the reference cancel identically. In particular the connected measurement is independent of that choice.

At a selected zero, the mixed coefficient of the product of the two \emph{relative} means is zero. The entire relative second moment in this channel is connected. If the reference has a pole in the common subtraction prescription, the disconnected product of the \emph{absolute} means can still carry its contribution. This distinction matters even when the one-boundary matching is exact.

\medskip
The order of averaging and multiplication explains the effect. For a common draw the two normalized amplitudes are complex conjugates. In the limit their product is $X_\rho(r_i)\overline{X_\rho(r_i)}=r_i^{-1/2}$ in every theory. No phase survives. With independent draws the phases can cancel in each mean before we multiply them.

For a geometric interpretation, write the unit constant function and the relative amplitude in an orthonormal basis of the finite ensemble,
\begin{equation}\label{vectors}
 e=(\sqrt{w_i})_i,\qquad
 v_\rho=\big(\sqrt{w_i}\,r_i^{-1/4}
                 e^{i\gamma_\rho\log r_i/2}\big)_i .
\end{equation}
Changing the zero rotates the components of $v_\rho$ while leaving every length fixed. The single-boundary mean measures the projection along $e$. The two-boundary connected observable measures the squared norm of the orthogonal component,
\begin{equation}\label{orthoproj}
 \langle e,v_\rho\rangle=F(\nu_\rho),\qquad
 \W_\rho=\|v_\rho-\langle e,v_\rho\rangle e\|^2,\qquad
 \|v_\rho\|^2=U_\mu .
\end{equation}
The same argument uses the constant function in $L^2(I,\mu)$ for a continuous law. For a fixed ensemble, the largest possible orthogonal component occurs when the projection along $e$ vanishes. Theorem~\ref{thm:match} realizes this orientation at any prescribed finite set of zeros and avoids it at all the others in the upper half-plane.

Di Ubaldo et al.~\cite{DILY} derive constraints on wormhole amplitudes from statistical positivity. Our bound also uses the common limiting second moment on the critical line. We vary the frequency at fixed limiting law. At finite $\lambda$, \eqref{totalfinite} can depend on $\rho$, and the raw coefficients carry factors $|a_\rho B(s_\rho)|^2$. A bulk computation could test the limiting ratio \eqref{ratio} without knowing the probabilities.

\medskip
Poincar\'e sums for rational CFTs can reproduce connected and disconnected terms on several tori~\cite{MMS}. The invariant Narain average includes terms associated with $T^2\times I$~\cite{CM}. Related averages give a restricted sum over Seifert manifolds~\cite{KY}. For our distribution along the path of Section~\ref{sec:lattice}, the bulk preparation matters. Shared topological boundary data can correlate separate systems~\cite{TorresYu,YuNarain}. Even disconnected fillings can give a covariance if averaged over a common external parameter. The wormhole interpretation of \eqref{projectedbulk} requires factorization of the disconnected sum \emph{after} preparation. The CFT calculation does not select a topology.

For comparison, the torus wormhole of Cotler and Jensen~\cite{CJgravity,CJ} has an Eisenstein representation involving zeta functions~\cite[Eq.~(6.6)]{DUP}. The modular lifts of random matrix correlations in~\cite{BoruchPRL,BoruchRMT} organize fluctuations in spin sectors. Our observable follows a gap along an exactly marginal deformation and requires no assumption of random matrix statistics. In a different setting, Godet~\cite{Godet} related zeta zeros to fluctuations of the Hartle--Hawking state in toroidal quantum cosmology. The scaling variable there is Newton's constant. Here $\lambda$ is a distance in conformal dimension from the Virasoro threshold, at fixed central charge.

The projected coefficient grows as the gap closes, yet at fixed temperature the scalar traces become indistinguishable. By following two independent inverse temperatures down to the gap scale we will recover the very same coefficient \eqref{power} from the thermal covariance in \eqref{thermalpower}.

\section{Thermal resolution of connected fluctuations}\label{sec:thermal}

\subsection{The gap scale and the angular integral}

At fixed $y>0$ the lattice sum bounds the gap derivative of the scalar trace uniformly along the path. Hence for any law on $I$,
\begin{equation}\label{fixed}
 \Var_{\mu_\lambda} A_{\lambda r}(y)=O_y(\lambda^2).
\end{equation}
Horocycle averages also probe zeta zeros in closed string amplitudes~\cite{CC,ACER}. Here the integrand varies with the gap, and the estimate in \eqref{fixed} loses uniformity as $y$ decreases.

At $x=0$ the modular $S$ transformation sends $iy$ to $i/y$. The light pair contributes $e^{-2\pi\lambda r/y}$, resolving different $r$ at $y$ of order $\lambda$. The scalar projection integrates over angles. Since the transformed height is $Y=y/(x^2+y^2)$, only a window of width of order $y$ around zero reaches comparable heights. The factor $\sqrt{Y/y}$ in $A$ compensates for this shrinking width. Every rational angle contributes similarly, with a suppression set by its denominator.

Introduce $X=y/\lambda$ and write $\phi_{\mathrm{E}}(q)$ for Euler's totient function. We will show that the function controlling all these contributions is
\begin{equation}\label{profile}
 T_X(r)=2\sum_{q=1}^\infty\frac{\phi_{\mathrm{E}}(q)}q
   \int_{\R}\frac{\exp\!\left[-\dfrac{2\pi r}{q^2X(1+t^2)}\right]-1}
                   {\sqrt{1+t^2}}\,\dd t .
\end{equation}
The subtraction in the numerator compares the pair with its value at $\e=0$. It makes each integral finite and disappears on centering. We use the endpoint theory here only to subtract a common function of temperature. The reference in \eqref{relative} remains at $1/100$.

The central estimate, valid for $0<y<1$ and uniformly in $r\in I$, is
\begin{equation}\label{uniform}
 \delta_{\mu_\lambda} A_{\lambda r}(y)
   =\delta_{\mu_\lambda}T_{y/\lambda}(r)
       +O_I\!\left(\frac{\lambda}{\sqrt y}\right).
\end{equation}
In particular, for fixed $X>0$ the error is $O_I(\sqrt{\lambda/X})$. We will keep the actual law $\mu_\lambda$ on the right hand side until we take a limit.

For $\tau=x+iy$ let $x'+iY$ denote its image in $\FF$. Then $Y$ is the maximum of $\Im\gamma\tau$ over $\gamma\in\Gamma$, since $|c\tau'+d|\ge1$ in $\FF$ for every primitive bottom row $(c,d)$. The inequalities
\begin{equation}
 \frac{\sqrt3}2\le Y\le\max(y,1/y)
\end{equation}
also follow directly. We use modular invariance of the full $P_\e$ to move the integration point before separating the terms of \eqref{split}. The light pair by itself has no such invariance.

Write $A_{\mathrm{end}}$ for the trace at $\e=0$. The zero-charge part cancels exactly in the difference with $A_{\mathrm{end}}$. By the derivative bound on $R_\e$, replacing the remaining gapped terms by their endpoint values costs $O_I(\lambda/\sqrt y)$ after projection. On $Y\le1$ the pair has bounded derivative as well. Using one period $0\le x\le1$, we are left with
\begin{equation}\label{fold}
 A_{\lambda r}(y)-A_{\mathrm{end}}(y)=
 2\int_{Y>1}\sqrt{\frac{Y}{y}}\left(e^{-2\pi\lambda rY}-1\right)\dd x
       +O_I\!\left(\frac{\lambda}{\sqrt y}\right).
\end{equation}

For $y<1$ any point with $Y>1$ determines a reduced fraction $d/q$ through the bottom row $(q,-d)$, oriented so that $q>0$. The condition is $|q\tau-d|^2<y$. If two primitive rows obeyed this inequality, then
\begin{equation}
 y|qd'-q'd|=\left|\Im\left[(q\tau-d)\overline{(q'\tau-d')}\right]\right|<y .
\end{equation}
The determinant must vanish. Conversely a row satisfying this condition takes $\tau$ above height one, where a translation suffices to reach $\FF$. Thus these intervals are disjoint and cover precisely the desired part of the angular integral.

For $q>1$ all the intervals lie inside the period, since $|qx-d|<\sqrt y<1$. At $q=1$ the two pieces at the ends of the period join into a single interval. Thus the multiplicity is $\phi_{\mathrm{E}}(q)$ including $\phi_{\mathrm{E}}(1)=1$. On each interval put $t=(x-d/q)/y$. We find
\begin{equation}\label{arcs}
 Y=\frac{1}{q^2y(1+t^2)},\qquad
 \sqrt{\frac Yy}\,\dd x=\frac{\dd t}{q\sqrt{1+t^2}},
 \qquad q^2y(1+t^2)<1 .
\end{equation}
The integral in \eqref{fold}, including its factor of two, is now \eqref{profile} restricted to the last inequality of \eqref{arcs}. Denote this finite sum of integrals by $T_{X,y}$.

To remove the restriction, use $0\le1-e^{-u}\le u$. The absolute integrand in \eqref{profile} including its prefactors is bounded by $4\pi r\phi_{\mathrm{E}}(q)/(Xq^3(1+t^2)^{3/2})$. This proves convergence. For the omitted part we can evaluate the relevant integral exactly,
\begin{equation}
 \int_{a'(1+t^2)\ge1}\frac{\dd t}{(1+t^2)^{3/2}}
 =2\left(1-\sqrt{(1-a')_+}\right)\le2\min(a',1),\quad a'>0 .
\end{equation}
Using $a'=q^2y$ gives
\begin{align}
 0\le T_{X,y}(r)-T_X(r)
 &\le\frac{8\pi r}{X}\sum_{q\ge1}\frac{\min(q^2y,1)}{q^2}
 \le\frac{24\pi r\sqrt y}{X}.
 \label{tail}
\end{align}
In the last step we split the sum at $\lfloor y^{-1/2}\rfloor$. Since $\sqrt y/X=\lambda/\sqrt y$, the error is of the same order as the one in \eqref{fold}. Centering proves \eqref{uniform}.

\subsection{The crossover and its two limits}

For fixed $X>0$, $T_X$ is continuous and strictly decreasing in $r$. Each integrand decreases, and the $q=1$ term alone gives a strict inequality. Weak convergence and \eqref{uniform} imply
\begin{align}
 \delta_{\mu_\lambda} A_{\lambda r}(\lambda X)&\longrightarrow
               \Ac_r(X)\equiv\delta_\mu T_X(r), \nonumber\\
 \Var_{\mu_\lambda} A_{\lambda r}(\lambda X)&\longrightarrow
                  V(X)\equiv\Var_\mu T_X>0 .
 \label{cross}
\end{align}
The convergence is locally uniform in $X>0$. Indeed, on each closed positive interval the functions $T_X$ and $T_X^2$ vary continuously in the supremum norm on $I$, so it suffices to approximate them by finitely many functions to apply weak convergence. Strict monotonicity and the assumption on the support of $\mu$ give the positivity.

\paragraph{Approaching from $y\gg\lambda$.}
On this side the pair has almost the same Boltzmann weight in every member, even at the largest folded height. Expanding the exponential and using
\begin{equation}\label{totient}
 \sum_{q\ge1}\frac{\phi_{\mathrm{E}}(q)}{q^z}=\frac{\zeta(z-1)}{\zeta(z)}
 \quad (\Re z>2)
\end{equation}
gives $T_X(r)=-Lr/X+O_I(X^{-2})$ with $L=8\pi\zeta(2)/\zeta(3)$. Equation~\eqref{totient} follows by multiplying by $\zeta(z)$ and using $\sum_{d\mid n}\phi_{\mathrm{E}}(d)=n$. The coefficient $L$ includes a factor of two from the pair and another from integrating $(1+t^2)^{-3/2}$. The quadratic error follows from $0\le e^{-u}-1+u\le u^2/2$.

Combining the expansion with \eqref{uniform}, we have
\begin{equation}\label{onset}
 \delta_{\mu_\lambda} A_{\lambda r}(y)=
 -L\frac{\lambda}{y}\delta_{\mu_\lambda}r
 +O_I\!\left(\frac{\lambda^2}{y^2}+\frac{\lambda}{\sqrt y}\right).
\end{equation}
Relative to $\lambda/y$ the two errors are of order $\lambda/y$ and $\sqrt y$. Hence in the joint limit $y\to0$, $\lambda/y\to0$,
\begin{equation}\label{limitlarge}
 \left(\frac{y}{\lambda}\right)^2\Var_{\mu_\lambda} A_{\lambda r}(y)
       \longrightarrow C_\infty=L^2\Var_\mu r .
\end{equation}
The additional condition $y\to0$ is essential when extracting this coefficient from \eqref{onset}.

\paragraph{Going further to $y\ll\lambda$.}
Now every fixed denominator eventually probes heights large enough to suppress the pair. The number of relevant denominators also grows. To keep track of them, introduce
\begin{equation}
 g_r(v)=1-e^{-2\pi r/v^2},\qquad h=\sqrt{X(1+t^2)} .
\end{equation}
We can rewrite \eqref{profile} as
\begin{equation}\label{riemann}
 -\sqrt X\,T_X(r)=2\int_\R\frac{\dd t}{1+t^2}
     \left[h\sum_{q\ge1}\frac{\phi_{\mathrm{E}}(q)}{q}g_r(qh)\right].
\end{equation}
At fixed $t$ the expression in brackets is a weighted Riemann sum. Integration by parts gives $I_r=\int_0^\infty g_r(v)\,\dd v=\pi\sqrt{2r}$. Since $g_r$ is positive and decreasing with $g_r(0^+)=1$, its unweighted sums satisfy
\begin{equation}
 0\le I_r-u\sum_{k\ge1}g_r(ku)\le u,\qquad u>0 .
\end{equation}
Writing $\mu_{\mathrm{M}}$ for the M\"obius function, we use
$\phi_{\mathrm{E}}(q)/q=\sum_{d\mid q}\mu_{\mathrm{M}}(d)/d$ to express the brackets as
\begin{equation}
 \sum_{d\ge1}\frac{\mu_{\mathrm{M}}(d)}{d^2}
       \left[dh\sum_{k\ge1}g_r(kdh)\right]
 \longrightarrow \frac{I_r}{\zeta(2)} .
\end{equation}
The inner sum with its prefactor is bounded by $I_{r_+}$ and converges uniformly in $r$ for each fixed $d,t$. The bound is summable against $d^{-2}$ and integrable against $\dd t/(1+t^2)$. We conclude that
\begin{equation}\label{smallprofile}
 \lim_{X\downarrow0}\sqrt X\,T_X(r)
       =-\frac{2\pi^2\sqrt{2r}}{\zeta(2)}=-12\sqrt{2r}
\end{equation}
uniformly on $I$. After multiplication by $\sqrt X$, the error in \eqref{uniform} is only $O_I(\sqrt\lambda)$, however small $X$ may be. Thus along any joint limit $\lambda\to0$, $y/\lambda\to0$,
\begin{equation}\label{limitsmall}
 \boxed{\displaystyle
 \frac y\lambda\,\Var_{\mu_\lambda} A_{\lambda r}(y)
       \longrightarrow C_0=288\,\Var_\mu\sqrt r .}
\end{equation}

It is instructive to put back the factor of $\sqrt y$ in \eqref{scalar}. The variance of $(P_{\lambda r})_0$ is $y$ times that of $A_{\lambda r}$. Far on the high-temperature side it therefore approaches $\lambda C_0$ to leading order. The growth of the variance of $A$ as $1/X$ and the small variance of the modularly normalized trace describe the same spectrum.

\subsection{Two temperatures and the double Mellin transform}

A measurement at equal temperatures gives only the diagonal of a function of two variables. For two independent inverse temperatures $y_j=\lambda X_j$ define
\begin{equation}\label{thermalcov}
 \mathcal C(X_1,X_2)=
  \E_\mu\big[\Ac_r(X_1)\Ac_r(X_2)\big],
 \qquad \Ac_r(X)=T_X(r)-\E_\mu T_X.
\end{equation}
We use bilinear covariance, with no conjugation of the second argument. The thermal functions are real. Applying \eqref{uniform} at each temperature, multiplying and using weak convergence gives
\begin{equation}\label{thermaljoint}
 \lim_{\lambda\downarrow0}
 \Cov_{\mu_\lambda}\big(A_{\lambda r}(\lambda X_1),A_{\lambda r}(\lambda X_2)\big)
     =\mathcal C(X_1,X_2),\qquad \mathcal C(X,X)=V(X).
\end{equation}
This convergence is locally uniform on the positive quadrant. On compact rectangles the profiles are uniformly bounded, the errors in each factor are $O_I(\sqrt\lambda)$ with constants depending on the rectangle, and the products of profiles form a compact subset of $C(I)$.

The same choice of $r$ on the two tori implies a definite sign even when the temperatures differ. For two independent labels $r,r'$ of law $\mu$,
\begin{equation}\label{temppair}
 2\mathcal C(X_1,X_2)=
 \E\!\left[(T_{X_1}(r)-T_{X_1}(r'))(T_{X_2}(r)-T_{X_2}(r'))\right].
\end{equation}
Both profiles decrease strictly with $r$, so the integrand is positive whenever $r\ne r'$. In particular $\mathcal C(X_1,X_2)>0$. This property concerns real positive temperatures. The arithmetic cancellations occur in the complex Mellin amplitudes.

We can make contact with the two-torus calculation without taking a limit inside the Mellin transform of the original partition function. The limiting function $T_X$ has its own Mellin transform. Its two asymptotic powers give a common strip $1<\Re s<3/2$. With $\beta=s-1/2$ and $c'>0$, the elementary integral we need is
\begin{equation}
 \int_0^\infty X^{\beta-1}\left(e^{-c'/X}-1\right)\dd X
       =(c')^\beta\Gamma(-\beta),\qquad 0<\Re\beta<1 .
\end{equation}
This follows by substituting $c'/X$ and integrating by parts. For real $1/2<\beta<1$ the integrand has a definite sign, and the resulting sum over $q$ converges absolutely. The same estimate at $\Re\beta$ justifies all interchanges for complex $\beta$.

The $t$ integral now gives $\sqrt\pi\,\Gamma(s-1/2)/\Gamma(s)$ and the $q$ sum gives \eqref{totient} at $z=2s$. Thus
\begin{align}
 \int_0^\infty T_X(r) X^{s-3/2}\,\dd X
 &= B(s)r^{s-1/2}\,
    \frac{\sqrt\pi\,\Gamma(s-1/2)}{\Gamma(s)}
          \frac{\zeta(2s-1)}{\zeta(2s)}\nonumber\\
 &= B(s)\ph(s)r^{s-1/2},
 \label{bridge}
\end{align}
where we used the completed zeta functional equation. At $s=1$ the residue of $\ph$ is $3/\pi$ and $B(1)=-4\pi\sqrt2$. The residue of \eqref{bridge} is therefore exactly the coefficient in \eqref{smallprofile}.

We can now recover the connected coefficients without identifying the two Mellin variables. Put $b(s)=B(s)\ph(s)$. For $1<\Re s,\Re t<3/2$ we obtain
\begin{align}
 \widehat{\mathcal C}(s,t)
  &:=\int_0^\infty\!\!\int_0^\infty
      \mathcal C(X_1,X_2)X_1^{s-3/2}X_2^{t-3/2}\,\dd X_1\dd X_2
                    \nonumber\\
  &=b(s)b(t)\left[F(s+t-1)-F(s-\tfrac12)F(t-\tfrac12)\right].
 \label{doubleprofile}
\end{align}
Indeed, by \eqref{smallprofile} and the large-$X$ expansion, $|T_X(r)|$ is bounded uniformly on $I$ by a constant times $\min(X^{-1/2},X^{-1})$. The product of these two bounds is integrable with the indicated Mellin weights. Fubini's theorem therefore applies to both terms of the covariance. The common label gives the argument $s+t-1$ in the first term. Separate averages give the product of moments in the second.

The bracket in \eqref{doubleprofile} is entire in both variables. The right hand side gives a meromorphic continuation, and the coefficient of $(s-s_\rho)^{-m_\rho}(t-\bar s_\rho)^{-m_\rho}$ is
\begin{equation}\label{thermalpower}
 |a_\rho B(s_\rho)|^2
   \left[F(\Re\rho-1)-|F(\nu_\rho)|^2\right].
\end{equation}
This is exactly the limit in \eqref{power}. On the critical line the first argument is $-1/2$ at every zero, and the two terms reproduce \eqref{balance}. Taking a single Mellin transform of the equal-temperature variance would lose the two independent variables needed to extract this coefficient.

We have taken the double Mellin transform of the limiting covariance in its own convergence region. No interchange of a small-gap limit with analytic continuation of the original torus integrals is needed. The physical link is the light pair. It controls the original reflected amplitude at cusp heights of order $1/\e$ and the thermal fluctuations through the modular images of those heights.

\section{Five theories and three Riemann zeros}\label{sec:example}

\subsection{Two matched zeros and a third measurement}

We use two zeros to choose the probabilities and reserve a third as an independent test. Order the zeros by increasing positive ordinate, and consider the first three, with imaginary parts approximately $14.135$, $21.022$ and $25.011$. We choose the five ratios
\begin{equation}\label{ratios}
 (r_1,r_2,r_3,r_4,r_5)=\frac1{70}(8,30,39,59,70).
\end{equation}
We impose vanishing complex means at $\rho_1$ and $\rho_2$ together with unit total mass. This gives five real equations. We then evaluate all three means again, keeping the probabilities fixed and increasing the accuracy of the overlap integral.

Table~\ref{tab:p} gives the probabilities at the largest scale in the spectral scan and in the limit obtained from the powers $r_i^{\nu_\rho}$. The smallest gap in this example is $8\times10^{-8}$ at the displayed finite scale. Even with such small gaps, the limiting weights give a poor estimate of the second probability. The gamma factor in \eqref{wall} is small at large imaginary argument. A small gap alone need not ensure a good relative approximation to an individual amplitude.

\begin{table}[!htb]
\centering
\caption{Probabilities for the five theories in order of increasing gap. The first row solves the finite-scale equations. The second uses the two limiting complex moments. We give rounded values for comparison.}\label{tab:p}
\begin{tabular}{@{}lccccc@{}}
\toprule
$70r_i$ & $8$ & $30$ & $39$ & $59$ & $70$\\
\midrule
$p_i(7\times10^{-7})$ & $0.246270$ & $0.076697$ & $0.202333$ & $0.234020$ & $0.240680$\\
$w_i$ & $0.202605$ & $0.181105$ & $0.242545$ & $0.175637$ & $0.198108$\\
\bottomrule
\end{tabular}
\end{table}

\begin{figure}[!htb]
\centering
\includegraphics[width=\linewidth]{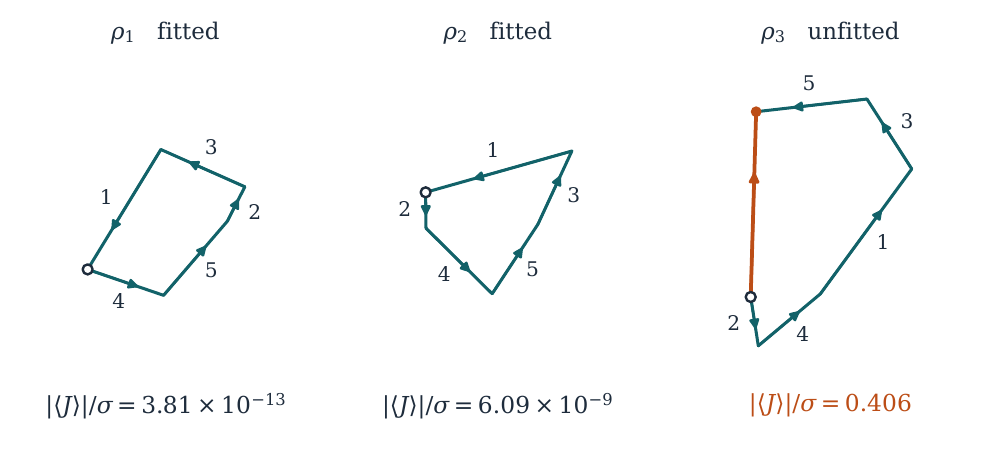}
\caption{Relative amplitudes at $\lambda=7\times10^{-7}$. Starting at the open circle, we add $p_iJ_\rho(r_i)/\sigma_\rho$ head to tail. Each label denotes the same CFT in all three panels. We change the order of addition for clarity. The orange arrow gives the sum at the third zero. The two closed polygons have nonzero sides, which contribute to the connected product even when the relative mean vanishes.}\label{fig:phasors}
\end{figure}

It is helpful to divide the complex mean by the standard deviation $\sigma_\rho=\sqrt{\Var_p J_\rho}$. This removes the very different overall sizes of the three overlaps. In Figure~\ref{fig:phasors} we draw the five terms in each normalized mean. The first two polygons close within the precision of the calculation. At the third zero the displacement is about $41\%$ of one standard deviation, as shown in Table~\ref{tab:check}. The same probabilities give all three polygons.

\begin{table}[!htb]
\centering
\caption{Fine-grid overlaps at $\lambda=7\times10^{-7}$. Write $R_\rho(q)=|\E_q J_\rho|/\sd_q J_\rho$ for either probability law $q$. We fitted $p$ at the first two zeros on the coarser grid. The last column uses the limiting weights $w$ without refitting.}\label{tab:check}
\begin{tabular}{@{}ccccc@{}}
\toprule
Zero & $|\E_p J_\rho|$ & $\sigma_\rho$ & $R_\rho(p)$ & $R_\rho(w)$\\
\midrule
$\rho_1$ & $4.85\times10^{-16}$ & $1.27\times10^{-3}$ & $3.81\times10^{-13}$ & $0.15197$\\
$\rho_2$ & $3.17\times10^{-14}$ & $5.21\times10^{-6}$ & $6.09\times10^{-9}$ & $0.05386$\\
$\rho_3$ & $7.34\times10^{-8}$  & $1.81\times10^{-7}$ & $0.40582$ & $0.20003$\\
\bottomrule
\end{tabular}
\end{table}

The last column of Table~\ref{tab:check} uses the same five overlaps with the limiting probabilities. The first two polygons now miss closure by about $15\%$ and $5\%$ of their respective standard deviations. The limiting moment equations alone do not enforce finite-gap matching.

We repeated the calculation at nine scales from $7\times10^{-7}$ down to $7\times10^{-23}$. All five probabilities exceed $0.076$ at every sampled scale. The third normalized mean in magnitude tends numerically to $0.4396$.

\begin{figure}[!htb]
\centering
\includegraphics[width=\linewidth]{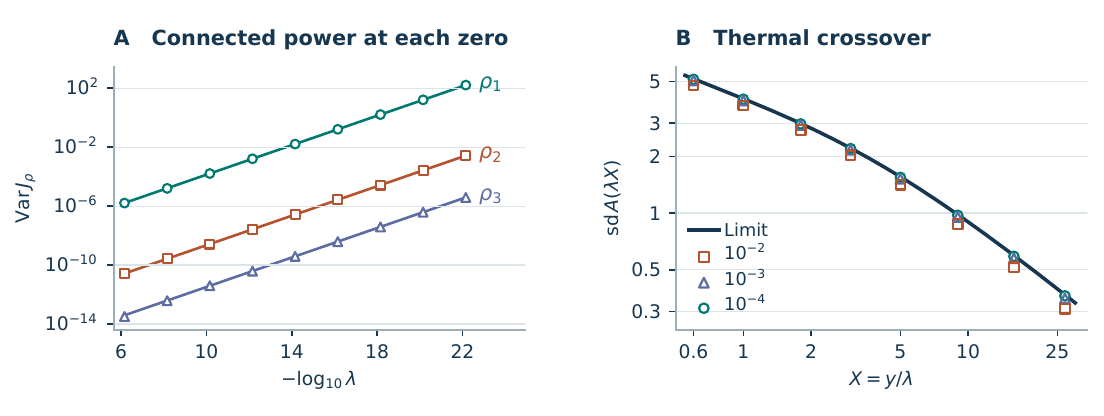}
\caption{Two measurements using \eqref{ratios}. (A) The points give $K_\rho/|a_\rho|^2$ evaluated on the finer grid with probabilities determined separately at each scale. Lines give the prediction \eqref{power} computed from $r_i$ and $w_i$. (B) The points give standard deviations of the angular trace for three gap scales with the fixed limiting probabilities $w_i$. At $\lambda=10^{-2}$ the fifth theory coincides with the reference. The solid curve gives $\sqrt{V(X)}$ from \eqref{cross}.}\label{fig:main}
\end{figure}

The variances themselves test both the coefficient and the exponent in \eqref{power}, as shown in Figure~\ref{fig:main}(A). At the largest scale the three values of $\sqrt\lambda\,\Var_p J_\rho$ differ from their limiting predictions by $-0.93\%$, $+1.09\%$ and $-16.47\%$, respectively. At the smallest scale the relative errors are all below $10^{-5}$.

\clearpage

We can now compare these widely separated variances on a common scale. With the unrounded limiting weights in Table~\ref{tab:p}, the three squared relative means in \eqref{balance} are zero, zero and $0.25756879$ to the precision shown. The common total is $U_\mu=1.59031976$. Thus
\begin{equation}\label{numW}
 (\W_{\rho_1},\W_{\rho_2},\W_{\rho_3})
      \simeq (1.59032,\ 1.59032,\ 1.33275).
\end{equation}
At the third zero about $83.8\%$ of the total is connected. The first two numbers are equal because their leading relative means vanish in the same limiting ensemble.

\begin{figure}[!htb]
\centering
\includegraphics[width=\linewidth]{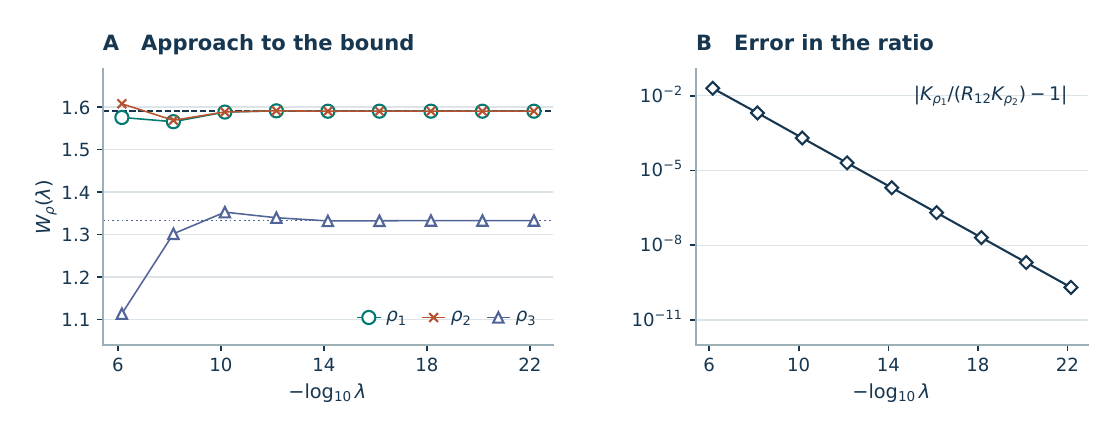}
\caption{(A) The three $W_\rho(\lambda)$ of \eqref{normfinite}. The first two sequences approach the dashed line from different starting points. The third approaches the dotted line. (B) Relative error in the ratio of the first two unnormalized coefficients, with $R_{12}$ given by \eqref{ratio}. Each marker uses the fine grid and weights fitted on the coarse grid.}\label{fig:ratio}
\end{figure}

At $\lambda=7\times10^{-7}$ the first two values of $W_\rho(\lambda)$ are $1.57556$ and $1.60767$. The latter exceeds the limiting bound even though the mean is already matched to numerical precision. The second moment in \eqref{totalfinite} still depends on the zero at this scale. Figure~\ref{fig:ratio}(A) tracks the approach to \eqref{numW}.

In the original normalization, \eqref{asimple} and \eqref{ratio} predict $R_{12}\simeq 56529.61$. The measured ratio starts near $55400.33$. Its relative error falls from about $2\%$ to $2\times10^{-10}$ over the scan, in line with the scale dependence in \eqref{rateratio}.

\subsection{Thermal correlations of the same five theories}

There are two useful ways to test the thermal calculation. First we can keep exactly the probabilities used in Figure~\ref{fig:phasors} and evaluate the scalar traces directly. The comparison in Table~\ref{tab:same} involves no further adjustment of the ensemble.

\begin{table}[!htb]
\centering
\caption{Standard deviations at $\lambda=7\times10^{-7}$. The first two measurements use identical probabilities. The last column shows the effect of replacing these by their limiting values in the profile.}\label{tab:same}
\begin{tabular}{@{}rccc@{}}
\toprule
$X$ & $\sd_p A_{\lambda r}(\lambda X)$ & $\sd_p T_X$ & $\sd_w T_X$\\
\midrule
$3$  & $2.427291$ & $2.428641$ & $2.213633$\\
$9$  & $1.071959$ & $1.072741$ & $0.982084$\\
$27$ & $0.401286$ & $0.401737$ & $0.368616$\\
\bottomrule
\end{tabular}
\end{table}

With the actual probabilities the direct angular integrals differ from the profile by less than $0.113\%$ at all three temperatures. With the limiting probabilities in the profile the discrepancies are around $9\%$. Equation~\eqref{uniform} bounds the error from replacing the CFT trace by the light-pair profile. A further change in the law has its own effect, which can easily dominate this error.

\begin{figure}[!htb]
\centering
\includegraphics[width=0.89\linewidth]{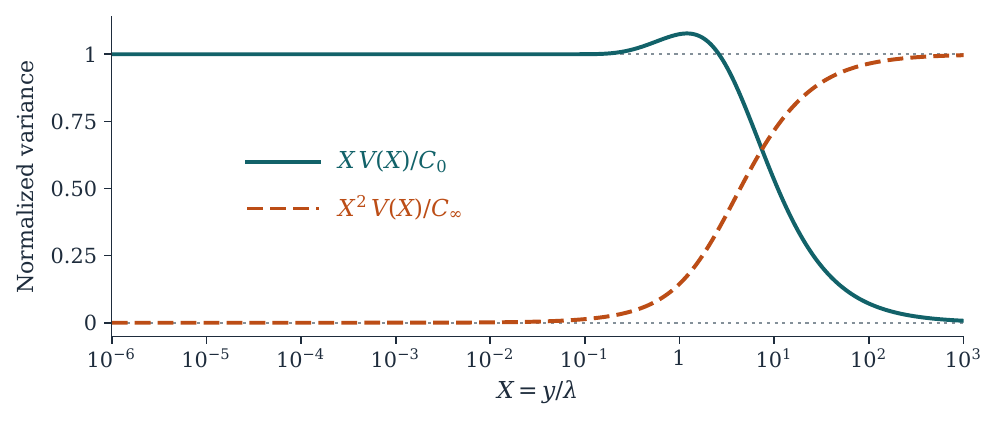}
\caption{Two rescalings of the same limiting variance $V(X)$ for the probabilities $w_i$. The solid curve tends to one on the left, with $C_0\simeq15.2251$ from \eqref{limitsmall}. The dashed curve tends to one on the right, with $C_\infty\simeq112.725$ from \eqref{limitlarge}. The location of their intersection depends on the normalizations.}\label{fig:ends}
\end{figure}

Second, we can hold the weights fixed at $w_i$ throughout and vary the gap scale. This ensemble need not match the reference at finite $\lambda$. It tests whether the fluctuations survive without adjusting the probabilities. Across the eight temperatures in Figure~\ref{fig:main}(B) the largest relative discrepancy in standard deviation falls from $15.6\%$ at $\lambda=10^{-2}$ to $1.35\%$ at $\lambda=10^{-4}$. Figure~\ref{fig:ends} follows the limiting variance much further in both directions.

Finally, for two distinct temperatures we compute the dimensionless correlation
\begin{equation}\label{corrcoef}
 \mathcal R(X_1,X_2)=
       \frac{\mathcal C(X_1,X_2)}{\sqrt{V(X_1)V(X_2)}} .
\end{equation}
The normalization removes the large change in the size of a fluctuation between the two regimes in Figure~\ref{fig:ends}. The correlation stays close to one for this particular ensemble. At the two ends, the centered profiles approach multiples of $\delta_\mu\sqrt r$ and $\delta_\mu r$, respectively. Their correlation need not reach one for a law with more than two support points.

\begin{figure}[!htb]
\centering
\includegraphics[width=\linewidth]{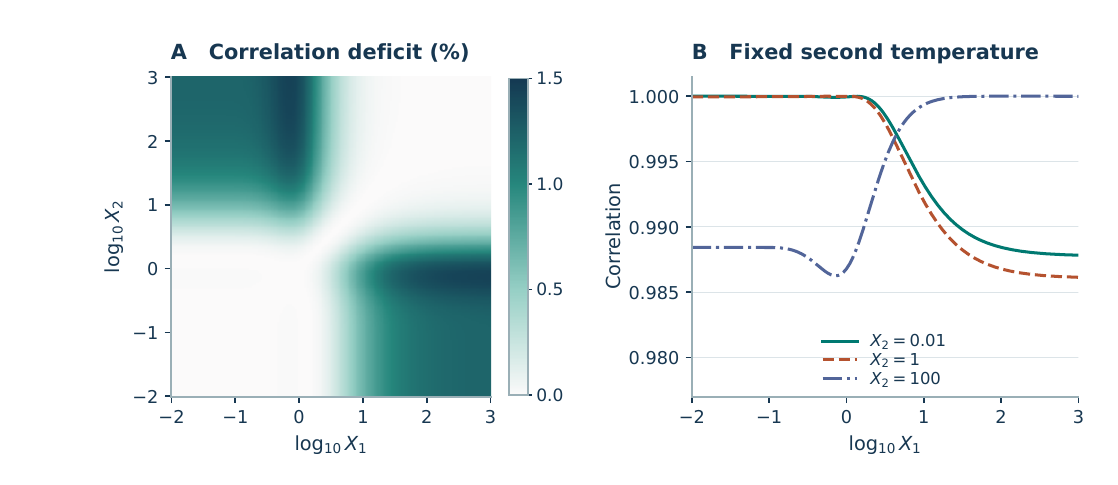}
\caption{Two-temperature correlations for the limiting law of Table~\ref{tab:p}. (A) The color gives $100(1-\mathcal R)$ on a logarithmic grid. The diagonal is zero by definition. (B) Three slices of $\mathcal R$ at fixed $X_2$. The smallest correlation on the full sampled grid is about $0.9856$.}\label{fig:temperatures}
\end{figure}

Appendix~\ref{app:numeric} describes the integrations and independent numerical checks. They test these particular ratios and temperatures at finite precision. Theorem~\ref{thm:match} proves existence for arbitrary finite selections, leaving open the behavior of the particular ratios \eqref{ratios} at all higher zeros.

\clearpage

\section{Discussion}\label{sec:discussion}

Two ensembles can have the same limiting weights and quite different matching properties at positive gap. In the five-theory example, freezing the weights spoils the agreement with the reference at the first two zeros, as Table~\ref{tab:check} shows. It leaves both limiting heights in Figure~\ref{fig:balance} unchanged. Thus observing saturation diagnoses a zero of the limiting complex moment. Establishing that an entire principal part vanishes at positive gap takes further information.

Heckman, Turner and Yu~\cite{HTY} discuss how the number of accessible moments limits an observer's ability to distinguish distributions of couplings. In our family the full thermal profile determines the limiting law of the gap ratio $r$. Consider the mean difference from the endpoint theory,
\begin{equation}
 G(X)=\lim_{\lambda\to0}\E_{\mu_\lambda}
  \left[A_{\lambda r}(\lambda X)-A_{\mathrm{end}}(\lambda X)\right]
   =\E_\mu T_X(r).
\end{equation}
The last equality follows from \eqref{fold} and \eqref{tail}. Given $G(X)$ for all $X>0$, we can divide its Mellin transform by $B(s)\ph(s)$ in \eqref{bridge} to recover $\E_\mu r^{s-1/2}$ on an open real interval. Because $r$ is bounded above and away from zero, this moment function extends to an entire function of $s$. Its values at $s=n+1/2$ for $n=0,1,\ldots$ give all polynomial moments. Since polynomials are dense in $C(I)$, these moments determine $\mu$. At fixed $\lambda$, matching the principal parts at the selected zeros in Theorem~\ref{thm:match} fixes only finitely many integrals against $\mu_\lambda$.

It would be interesting to extend this analysis to irrational theories with only Virasoro symmetry, where the survival of poles is discussed in Appendix D of \cite{EP}. Our free bosons still have chiral currents after we choose a Virasoro projection. The challenge is to find a family without these currents where one can move a scalar to threshold and control the rest of the spectrum uniformly.

For a bulk interpretation one would like to derive the law of the gaps from a choice of boundary conditions or state preparation. Higher connected moments could probe this preparation. In the thermal limit a product of $n$ profiles with a common draw involves $F(\sum_j(s_j-1/2))$ after division by the individual factors $b(s_j)$. Subtracting the products associated with partitions of the boundaries would probe which labels are shared. The two-boundary measurement is the first instance in which this distinction is visible.

A two-boundary test already follows from \eqref{balance}. Choose one saturated mode $\rho_0$ as a reference for the height. For any other zero $\sigma$ on the critical line,
\begin{equation}
 \lim_{\lambda\downarrow0}\frac{W_\sigma(\lambda)}{W_{\rho_0}(\lambda)}
 =1-\frac{|F(\nu_\sigma)|^2}{U_\mu}\leq 1 .
\end{equation}
Testing the inequality requires no knowledge of the probabilities. The deficit probes the distribution. In the five-theory example the first two modes reach the same limiting height, while the third reaches $83.804\%$ of it. A bulk preparation that reproduces these moments and factorizes on disconnected fillings must account for both the equality and the deficit in its projected wormhole amplitude.

\clearpage
\appendix
\begingroup\linespread{1.105}\selectfont
\section{Uniform bounds and dependence on the moduli}\label{app:estimates}

The estimates needed in the text concern two rather different limits. For derivatives in $s$ we need uniform bounds all the way to $\e=0$ after removing the leading power. For real analyticity in the gap, a neighborhood of each strictly positive $\e$ suffices. We give the details separately.

At $\tau'=x'+iY\in\FF$ let
\begin{equation}
 \mathcal O(\tau')=e^{-2\pi aY}|\eta(\tau')|^{-2}
       =\prod_{n\ge1}|1-e^{2\pi in\tau'}|^{-2}.
\end{equation}
Since $Y\ge\sqrt3/2$, this product is bounded and $|\mathcal O-1|\le C e^{-2\pi Y}$ by expanding its logarithm. Let $L'$ exclude the zero charge and the two light vectors from $L$. Equation~\eqref{split} gives
\begin{align}
 R_\e(\tau')={}&\sqrt Y\, \mathcal O(\tau')
       \sum_{p\in L'} e^{-2\pi Y(\Delta_\e(p)-a)+2\pi ix'J(p)}
       +2\sqrt Y\, (\mathcal O(\tau')-1)e^{-2\pi\e Y} .
 \label{remainder}
\end{align}
The second term is necessary since \eqref{split} isolated only the ground states of the pair.

Let $|p|$ be the Euclidean norm of the original lattice coordinates. Compactness of the closure of the path and \eqref{charges} give $\Delta_\e(p)\ge c_1|p|^2$ and $|\partial_\e\Delta_\e(p)|\le c_2|p|^2$. On $L'$ we also have $\Delta_\e-a\ge\delta=1/20$. Taking a convex combination of the two lower bounds with sufficiently little weight on $c_1|p|^2-a$ gives
\begin{equation}
 \Delta_\e(p)-a\ge\delta/2+c_3|p|^2,\qquad c_3>0 .
\end{equation}

Spin is constant along the path. Differentiating \eqref{remainder} therefore gives the bound
\begin{equation}
 |\partial_\e R_\e(\tau')|\le C Y^{3/2}
   \left(e^{-\pi\delta Y}\sum_{p\in L'}|p|^2e^{-2\pi c_3Y|p|^2}
          +e^{-2\pi Y}\right).
\end{equation}
The sum converges uniformly, as does the corresponding undifferentiated sum. In particular the bound applies at the folded argument used in Section~\ref{sec:thermal}. Its choice depends only on $\tau$, so differentiating in $\e$ never differentiates the modular transformation.

Take $s$ in a closed disk $K$ inside $0<\Re s<1/2$. The Eisenstein series at $w=1-s$ has $1/2<\Re w<1$. Its Fourier expansion in our normalization is
\begin{align}
 \EE(\tau',w)={}&Y^w+\ph(w)Y^{1-w} \nonumber\\
 &+\frac{2\sqrt Y}{\Lambda(w)}\sum_{n\ne0}
 |n|^{w-1/2}\sigma_{1-2w}(|n|)
 K_{w-1/2}(2\pi|n|Y)e^{2\pi inx'} ,
 \label{fourier}
\end{align}
where $\sigma_u(n)=\sum_{d\mid n}d^u$ and $K_\nu$ is the modified Bessel function. In this region $\zeta(2w)$ has an absolutely convergent Euler product. The divisor sums grow at most polynomially, while the integral representation of $K_\nu(v)$ with integrand $e^{-v\cosh t}\cosh(\nu t)$ gives exponential decay uniformly for $\nu$ on compact sets. Thus the expansion is holomorphic there and grows at most polynomially in $Y$ uniformly on $K$.

It follows that the compact part of \eqref{unfold} and the integral of the gapped terms against the reflected series are holomorphic and uniformly bounded on $K$. The reference pair decays with a fixed positive gap. For the moving pair, the difference between \eqref{incoming} and the power in \eqref{wall} is
\begin{equation}
 -2\int_0^1 e^{-2\pi\lambda rY}Y^{-1/2-s}\,\dd Y
 +2\ph(1-s)\int_1^\infty e^{-2\pi\lambda rY}Y^{s-3/2}\,\dd Y .
\end{equation}
Both integrals admit integrable majorants even with the exponentials replaced by one, since $\sup_K\Re s<1/2$. This proves the asserted bound on $D_\lambda$. Cauchy's formula on a slightly smaller disk also bounds every fixed number of derivatives of $D_\lambda$.

For real analyticity fix a positive scale in the physical interval and complexify $\lambda$ locally in \eqref{charges}. The coefficients $z_j$ and $1/z_j$ are holomorphic and have uniformly positive real parts in a small neighborhood. By shrinking the neighborhood, the change in $\Re\Delta$ is bounded by an arbitrarily small multiple of $|p|^2$, uniformly for $r\in I$. The preceding Gaussian bound on $L'$ persists with a smaller $c_3$, and the light pair has $\Re(\lambda r)>0$ there. The phase still contains the original spin. The resulting absolutely convergent integral is locally holomorphic in $\lambda$ and $s$. Taking $s$ derivatives on a small circle proves the real analyticity used in \eqref{exactweights}. The neighborhood can shrink as $\lambda\downarrow0$.

\section{A positive simplex avoiding the other zeros}\label{app:geometry}

We prove \eqref{weights}. The two issues are strict positivity of all the weights and the infinitely many inequalities for unselected zeros. Having one extra vertex beyond the dimension of the real vector space allows us to address them in succession.

For $0<r<1$ set $T=-\log r$. Let $\ell$ be a nonzero real linear functional on $\R^d$, $d=2N$. Applying it to \eqref{curve} gives a finite real sum of terms of the form
\begin{equation}
 e^{\alpha_\rho T}(-T)^j
 \left(A_{\rho j}\cos(\beta_\rho T)+B_{\rho j}\sin(\beta_\rho T)\right),
 \qquad
 \alpha_\rho=\frac{1-\Re\rho}{2},\quad
 \beta_\rho=\frac{\Im\rho}{2}.
\end{equation}
Choose the largest exponent $\alpha$ with a nonzero coefficient, and among these terms the largest degree $k$. After division by $e^{\alpha T}T^k$ the result is $f(T)+o(1)$, where $f$ is a nonzero real trigonometric polynomial. At fixed $\alpha$ the frequencies are positive and distinct because we took just the upper half-plane.

The mean of $f$ on $[0,L]$ tends to zero as $L\to\infty$, while its mean square tends to a strictly positive number by integrating the products of sines and cosines. Since $f^2\le\|f\|_\infty |f|$, the positive and negative parts both have positive lower bounds on their long interval averages. Thus $f$ takes values bounded away from zero with both signs at arbitrarily large $T$. We conclude that $\ell(v(e^{-T}))$ is unbounded in both directions. There is no rational independence requirement on the ordinates.

For every unit functional choose a point where its value is positive. The same strict inequality holds in a neighborhood of that functional. Compactness of the unit sphere gives a finite set of points such that the maximum over those points is positive for every unit functional. The minimum of these maxima is strictly positive. By separation their convex hull contains a ball about zero, and this property persists under sufficiently small perturbations of the ratios.

We can make these perturbations so that every $d$ columns are linearly independent. Indeed the curve spans $\R^d$ by the preceding argument. The determinant for any $d$ choices is therefore a real analytic function of the ratios which is not identically zero. Its zero set has empty interior. We need only avoid finitely many such sets and coincidences among the ratios. By Carath\'eodory's theorem the origin is a convex combination of at most $d+1$ of the resulting points. Linear independence excludes every combination with at most $d$ points. A minimal combination thus has $d+1$ affinely independent vertices and all its weights are positive.

Fix the first $d$ vertices, and let $W$ be their invertible $d\times d$ column matrix. Vary the last ratio $r$ in an open interval where the vertices remain distinct and the barycentric coordinates remain strictly positive. The first $d$ rows of the barycentric equations give
\begin{equation}
 \begin{pmatrix}w_1(r)\\ \vdots\\ w_d(r)\end{pmatrix}
       =-w_{d+1}(r)W^{-1}v(r).
\end{equation}
For any unselected zero $\sigma$ the vanishing of its moment would therefore require
\begin{equation}\label{forbidden}
 r^{\nu_\sigma}
   =\left(r_1^{\nu_\sigma},\ldots,r_d^{\nu_\sigma}\right)W^{-1}v(r).
\end{equation}
As a function of $u=\log r$ the right hand side is a linear combination of $u^je^{\nu_\rho u}$ and $u^je^{\bar\nu_\rho u}$ with $j<m_\rho$. Apply the differential operator
\begin{equation}
 \prod_{\rho\in S}
   \left(\frac{\dd}{\dd u}-\nu_\rho\right)^{m_\rho}
   \left(\frac{\dd}{\dd u}-\bar\nu_\rho\right)^{m_\rho}.
\end{equation}
It kills the right hand side and multiplies the left hand side by a nonzero constant. This proves that \eqref{forbidden} cannot hold identically on the interval. Its solutions for each $\sigma$ form a discrete set. Removing their countable union still leaves choices of $r$ in the interval. Fixing any of them proves \eqref{weights}.

\section{Numerical evaluation}\label{app:numeric}

We integrate \eqref{unfold} at $w=1-s_\rho$ using \eqref{fourier}. On $Y\ge1$ the only constant term of $\EE$ at this argument is $Y^w$. For the two light charges above a height $Y_s\ge1$ the remaining integral is
\begin{equation}
 2\int_{Y_s}^\infty Y^{\kappa-1}e^{-2\pi\e Y}\,\dd Y
     =2(2\pi\e)^{-\kappa}\Gamma(\kappa,2\pi\e Y_s),
 \qquad \kappa=\tfrac12-s_\rho ,
\end{equation}
where $\Gamma(\kappa,x)$ is the upper incomplete gamma function. We subtract the reference contribution with its own gap. We insert the moving gap directly into this expression and into the exponent for the light pair. Computing it by subtracting $1/12$ from a rounded value of $z_1$ would lose the pair's gap entirely at the smallest scales.

We fit the probabilities with $Y_s=1$ and then recompute the overlaps with $Y_s=64$ and unchanged probabilities. We also integrate the tail by deforming the contour in $\log Y$ down by $1.2i$, including the initial vertical segment. The exponential still decays since $\cos(1.2)>0$. The two evaluations of the tail at the finer split differ by at most $3.1\times10^{-14}$ in absolute value.

The two grids use 24 and 44 Gauss--Legendre nodes per angular interval, lower arc parameter and logarithmic octave. We truncate the remaining integral at heights 128 and 512, respectively. The Fourier cutoffs are 9 and 16, the bounds on $(|k_j|,|\ell_j|)$ are $(4,22)$ and $(8,36)$, and the eta products use 8 and 14 factors. We use 55 decimal digits for the zeros and incomplete gamma inputs and double precision for the gapped sums and quadrature. The largest change of a member overlap between grids is below $4.5\times10^{-14}$ across the nine scales.

As a separate check at $\lambda=7\times10^{-7}$ we enumerate signed lattice charges, expand the eta product using partition numbers and evaluate Bessel functions directly. We use linear height in each dyadic interval up to $Y=256$ and the variable $\sqrt{1-Y^2}$ below $Y=1$. This calculation shares the analytic incoming term and uses the same probabilities. The largest absolute change from the fine grid is below $3.5\times10^{-14}$ and the third normalized mean in magnitude is $0.40582464$. The small residuals at the selected frequencies depend on the integration method. These comparisons estimate numerical stability and give no rigorous error enclosures.

We fold midpoint samples in the angular variable into $\FF$ and subtract the entire common zero-charge sector before forming the variance. We use the symmetry under $x\mapsto-x$ and take $\lceil 2/y\rceil$ and $\lceil4/y\rceil$ points on a half-period (with a minimum of 60 in the fixed-weight scan), increasing the lattice and eta cutoffs from $(4,24,8)$ to $(6,32,12)$. For Figure~\ref{fig:main}(B) the numerical files record standard deviations of $P_0$ divided by $\sqrt\lambda$. The plotted values include a further division by $\sqrt X$ to give standard deviations of $A$.

For the limiting function, expanding \eqref{profile} and applying \eqref{totient} gives
\begin{equation}\label{series}
 T_X(r)=2\sqrt\pi\sum_{n=1}^\infty\frac{(-2\pi r/X)^n}{n!}
   \frac{\Gamma(n)}{\Gamma(n+1/2)}
   \frac{\zeta(2n)}{\zeta(2n+1)}.
\end{equation}
At fixed $X>0$ we can exchange the expansion with the sum and integral since $e^u-1\le u e^{2\pi r_+/X}$ for the positive arguments in the expansion. The series is useful at moderate and large $X$.

At small $X$ the alternating terms in \eqref{series} can be extremely large. We split the sum in \eqref{profile} at $Q=\lceil8/\sqrt X\rceil$. For $q\le Q$ we integrate after $t=\sinh u$, with 16 Gauss--Legendre nodes on each unit interval up to $u=26$ and symmetry about the origin. For $q>Q$ we expand only the tail, where the exponential argument is uniformly small. Writing $v=2\pi r/X$, the first $n$ terms give
\begin{equation}
 2\sum_{k=1}^n \frac{(-v)^k}{k!}\,\mathrm B(k,1/2)
 \left(\frac{\zeta(2k)}{\zeta(2k+1)}
       -\sum_{q\le Q}\frac{\phi_{\mathrm E}(q)}{q^{2k+1}}\right).
\end{equation}
Here $\mathrm B$ is the Euler beta function. We compute the difference in parentheses at 120-digit precision. Bounding the Taylor remainder under the integral, using $\phi_{\mathrm E}(q)\le q$ and comparing $\sum_{q>Q}q^{-2n-2}$ with an integral gives the absolute truncation bound
\begin{equation}
 \frac{2\,\mathrm B(n+1,1/2)\,Q}{(n+1)!(2n+1)}
        \left(\frac{v}{Q^2}\right)^{n+1}.
\end{equation}
For $n=9$ this bound is below $1.1\times10^{-14}$ on our grid. It concerns only the analytic tail truncation.

An independent way to integrate each low denominator uses
\begin{equation}
 I(a')=\int_\R\left(1-e^{-a'/\cosh^2u}\right)\dd u,\qquad
 I'(a')=\frac{2D(\sqrt{a'})}{\sqrt{a'}},
 \qquad D(v)=e^{-v^2}\int_0^v e^{w^2}\,\dd w .
\end{equation}
This identity follows by setting $z=\tanh u$ after differentiation. With different summation cutoffs the two calculations of $V(X)$ agree to within $1.6\times10^{-13}$ in relative terms over the plotted grid. Both evaluate the limiting function, independently of the finite-temperature lattice integration.

For Figure~\ref{fig:ratio} we recompute $W_\rho(\lambda)$ from the five fine-grid overlaps and the probabilities fitted on the coarse grid at each scale. We evaluate the three $B(s_\rho)$ and the simple-zero factors \eqref{asimple} at 65 decimal digits before conversion to floating point. For the limiting law we solve the real system with rows $1,\Re r_i^{\nu_\rho},\Im r_i^{\nu_\rho}$ at the two selected zeros. The variance computed as a sum over pairs agrees with \eqref{balance} to better than $10^{-59}$ in this calculation.

We also evaluate $d_\rho$ in \eqref{onecorrection} without fitting the ratio. Split off the light pair above height $Y_s$ and set $\e=0$ in the regular integral. Subtract the fixed reference and $2Y_s^{-\nu_\rho}/(-\nu_\rho)$, the integral of the endpoint pair from zero to $Y_s$. Both $Y_s=1$ and $64$ give $-24.13551$ for the coefficient of $\sqrt\lambda$ in \eqref{rateratio} for the first two zeros. At $\lambda=7\times10^{-17}$ the relative error divided by $\sqrt\lambda$ is $-24.13491$.

For Figure~\ref{fig:temperatures} we use the five values of $T_X(r_i)$ at each of 458 temperatures. The matrix with entries $\sqrt{w_i}\,\Ac_{r_i}(X)$ has one row for each $X$. Multiplying it by its transpose gives the covariance matrix. Its diagonal reproduces the variance in Figure~\ref{fig:ends}. Computing the entries by \eqref{temppair} instead gives a maximum relative difference below $10^{-13}$ on the grid. These comparisons test numerical consistency. They do not bound the error of a continuum extrapolation.

\section{Scope of the formalization}\label{app:formal}

The Lean~4.34 development starts from the explicit two-boson lattice trace \eqref{partition}. The choice of the conformal manifold, its CFT interpretation and the Virasoro character count in \eqref{signed} are given in Section~\ref{sec:lattice}. The formalization uses a theta kernel for analytic bounds for which Appendix~\ref{app:estimates} uses a Fourier expansion.

The single-theory result uses the common modular subtraction \eqref{eq:geom-single}. The relative observable uses the same fixed reference at every scale. The formalization covers Theorem~\ref{thm:single}, the overlap estimate \eqref{wall} and the connected scaling law \eqref{power}. It defines the connected coefficient by a two-variable limit and proves the variance identity.

Lean verifies both directions of \eqref{criterion}. For each zero and each $\eta>0$ the bound requires $W_\rho(\lambda)\le U_\mu+\eta$ for all sufficiently small positive $\lambda$. The scale can depend on the zero and on $\eta$. The proof also gives \eqref{balance} and its equality condition. In Theorem~\ref{thm:match} the same moving probabilities that match the principal parts in parts~1 and~2 give the limiting saturation set in part~3.

For the thermal observable the formalized results cover the fixed-$X$ crossover in \eqref{cross} and its large-$X$ onset. The small-$X$ argument \eqref{riemann}--\eqref{limitsmall}, the Mellin transform \eqref{bridge} and the numerical example are separate calculations in the paper.

The ratios, finite-gap correction, two-temperature formulas and the bulk interpretation of Section~\ref{sec:gravity} lie outside the formalization. The RH equivalence allows arbitrary multiplicities and takes no proof of RH as input.

The formalization depends on a private library and is omitted from this release. The ancillary files include the numerical data and the scripts needed to reproduce the plots and checks. The numerical tests use finite precision and do not enter the existence argument in Appendix~\ref{app:geometry}.

\par\endgroup

\bigskip
\phantomsection
\addcontentsline{toc}{section}{References}
\begingroup
\linespread{1.11}\selectfont
\setlength\bibitemsep{0.30\baselineskip}
\printbibliography[heading=bibliography]
\endgroup
\end{document}